\documentclass[11pt,a4paper]{article}
\usepackage[T1]{fontenc}
\usepackage[utf8]{inputenc}
\usepackage{lmodern}
\usepackage{amsmath,amssymb,amsthm}
\usepackage[margin=25mm,headheight=14pt,headsep=7mm,footskip=12mm]{geometry}
\usepackage[nopatch=footnote]{microtype}
\usepackage{fancyhdr}
\usepackage{needspace}
\usepackage{xcolor}
\definecolor{ink}{RGB}{21,66,93}
\usepackage[colorlinks=true,allcolors=ink,bookmarksnumbered=true,
  pdftitle={Lieb's optimal flux problem at quarter filling on the square lattice},pdfauthor={Qiwei Zhang}]{hyperref}

\numberwithin{equation}{section}
\newtheorem{theorem}{Theorem}[section]
\newtheorem{proposition}[theorem]{Proposition}
\newtheorem{corollary}[theorem]{Corollary}
\newtheorem{lemma}[theorem]{Lemma}

\title{\Large\bfseries Lieb's optimal flux problem at quarter filling\\[2pt] on the square lattice}
\author{\large Qiwei Zhang}
\date{}
\begin{document}
\maketitle
\begin{abstract}
At quarter filling, the optimal flux for free fermions on a square torus depends on the side length $L$ modulo four. For unit-modulus nearest-neighbor hopping, every minimizer has uniform flux $\pi/2$ or $-\pi/2$ when $4\mid L$ and $L\ge512$. For all sufficiently large $L\equiv2\pmod4$, a period-two modulation lowers the total energy below the best uniform value by $(C_\square+o(1))(5-\sqrt{24})^{L/2}$, with $C_\square\simeq4.23$, even after both boundary twists have been optimized. On the plane, only the two uniform quarter-flux fields minimize the energy density among periodic fluxes of arbitrary period. A computer-assisted sum-of-squares bound confines the torus minimizers to a neighborhood of these fields, where winding currents determine the optimal modulation.
\end{abstract}

\section{Introduction}\label{sec:1}

\subsection{The finite square}\label{sec:1.1}

Lieb~\cite{ref1} asked whether a flux of $\pi/2$ through each plaquette minimizes the sum of the lowest quarter of the eigenvalues of a hopping matrix on a large periodic square. The number of sites must be divisible by four, so every even side length is admissible. We find that uniform flux is optimal on all sufficiently large squares of side $4k$ and loses to a modulation on all sufficiently large squares of side $4k+2$. The gain on the latter squares tends to zero even when summed over the whole lattice.

Let $\Lambda_L=(\mathbb Z/L\mathbb Z)^2$, with $L\ge4$ even. For one species of fermions the hopping matrix is
\begin{equation}\label{eq:1.1}
(H_A)_{xy}=
 \begin{cases}
 e^{iA_{xy}},& x,y\ \text{nearest neighbors},\\
 0,&\text{otherwise},
 \end{cases}
 \qquad A_{yx}=-A_{xy}\pmod{2\pi}.
\end{equation}
Let $z_f=e^{i\Phi_f}$ be the counterclockwise product around a face $f$. A change of gauge at the sites conjugates $H_A$ by a diagonal unitary. Once the $z_f$ are fixed, the gauge class is determined by the products along two fixed cycles, one horizontal and one vertical. We call their arguments \emph{twists} and minimize over both throughout.

Write $\lambda_1\le\cdots\le\lambda_{L^2}$ for the eigenvalues, counted with multiplicity, and put
\begin{equation}\label{eq:1.2}
\begin{aligned}
 E_L(A)&=\sum_{j=1}^{L^2/4}\lambda_j(H_A),\qquad E_*(L)=\min_A E_L(A),\\
 E_U(L)&=\min_{\sigma=\pm1}\ \min_{\Phi_f\equiv\sigma\pi/2}E_L(A).
 \end{aligned}
\end{equation}
A uniform field of either sign exists since the product of its plaquette phases is one. Complex conjugation interchanges the two signs.

\Needspace{4\baselineskip}
\begin{theorem}[Optimal flux on the torus]\label{th:1.1}
For every even $L\ge512$, each field attaining $E_*(L)$ admits a gauge in which the bonds are periodic with period two in both directions.

\begin{enumerate}
\item If $4\mid L$, then $E_*(L)=E_U(L)$. Every minimizer has the same flux on every face, either $\pi/2$ or $-\pi/2$.
\item If $L=2m$ with $m$ odd, set $r=5-\sqrt{24}$. As $m\to\infty$ through odd integers,
\begin{equation}\label{eq:1.3}
\begin{aligned}
   E_U(2m)-E_*(2m)&=(C_\square+o(1))r^m,\\
   C_\square&=\frac{\sqrt{96}}{2\pi}
       \left(\frac{2\sqrt6/\pi}{8\kappa}-1\right)>0,
   \end{aligned}
\end{equation}
where $\kappa$ is the curvature in \eqref{eq:5.2}. Numerically $C_\square\simeq4.2261$. In particular every minimizer is nonuniform for all sufficiently large $L\equiv2\pmod4$.
\end{enumerate}
\end{theorem}

The threshold $512$ suffices for the period reduction and for uniform optimality when $4\mid L$. On the other sequence of squares, \eqref{eq:1.3} rules out every constant flux for large $L$, since a constant field with energy at most $E_U(L)$ must already have flux $\pm\pi/2$ for $L\ge512$ (Section~\ref{sec:4.2}).

The two sequences differ in the effect of a translation on a single cycle. Moving a vertical cycle one column to the right multiplies its holonomy by the product of the $L$ intervening plaquettes. At uniform quarter flux this factor is
\begin{equation}\label{eq:1.4}
e^{iL\pi/2}=(-1)^{L/2}.
\end{equation}
Thus a one-column translation preserves the gauge class when $4\mid L$ but reverses the cycle product when $L\equiv2\pmod4$. In the latter case a period-two modulation can survive averaging over translations at fixed twists. Whether it lowers the energy depends on the response of the occupied band.

\subsection{The plane}\label{sec:1.2}

On $\mathbb Z^2$ we impose periodicity on the plaquette phases. Their mean flux may be irrational in units of $2\pi$. Let $e_A(\rho)$ be the ground-state energy per site at density $\rho$, defined in \eqref{eq:2.1}, and write $U_q$ for a field with constant flux $2\pi/q$ or $-2\pi/q$. We denote the spatial mean by $\langle\cdot\rangle$. A mean over neighboring faces $f\sim g$ counts each unoriented edge once and gives equal weight to the two axes. Put
\begin{equation}\label{eq:1.5}
G=\langle\cos^2\Phi_f\rangle,\qquad
 h_4=\langle1+\cos(\Phi_f+\Phi_g)\rangle_{f\sim g},
 \qquad d_4=G+h_4.
\end{equation}

\Needspace{4\baselineskip}
\begin{theorem}[Bulk rigidity]\label{th:1.2}
For every periodic plaquette field on the plane,
\begin{equation}\label{eq:1.6}
e_A(1/4)-e_{U_4}(1/4)\ \ge\ 0.0011\,d_4.
\end{equation}
The only minimizing periodic fluxes are the two constant orientations.
\end{theorem}

Each term in \eqref{eq:1.5} is needed. The first vanishes on an arbitrary arrangement of the two signs. On such an arrangement the second, multiplied by the number of faces in a cell, counts exactly the neighboring pairs of opposite sign. Conversely, $h_4$ vanishes on every checkerboard with alternating fluxes $\pi/2+t$ and $\pi/2-t$, for which $G=\sin^2t$.

Consider, for example, two parallel walls separating regions of opposite sign in a cell of width $M$. Their defect per site is $2/M$. A fixed absolute error in the energy density would obscure the cost of sufficiently distant walls. This is why we estimate errors relative to $d_4$ throughout the bulk comparison. Section~\ref{sec:3.4} computes the energy per unit length of a prescribed straight wall.

\subsection{Related results and further questions}\label{sec:1.3}

The proposal of one flux quantum per particle arose in the study of orbital diamagnetism on lattices~\cite{ref2,ref3}. In the uniform problem, changing the flux changes the number of states below a spectral gap. This accounts for a cusp of the fixed-density energy at a matched filling~\cite{ref4}. Our variational problem allows independent changes of the individual plaquettes. Other versions assign an energy to the magnetic field~\cite{ref5} or restrict the links to a discrete gauge group~\cite{ref6}. Here the entire energy is the sum in \eqref{eq:1.2}.

At half filling Lieb~\cite{ref7} proved the $\pi$-flux theorem by reflection positivity. Macris and Nachtergaele~\cite{ref8} developed the reflection argument for more general graphs. For $\mathbb Z_2$ fields, Goller and Porta~\cite{ref9} obtained an extensive cost for zero-flux plaquettes. In the continuous problem one can make a defect arbitrarily small on a single face. We obtain a lower bound proportional to $1+\cos\Phi_f$ by estimating the loss in a determinant reflection at each imaginary frequency. The connection between determinants and flux optimization goes back to Lieb and Loss~\cite{ref10}.

At fillings $1/3$ and $1/5$ the first band is isolated, as it is at $1/4$. We prove a common divisibility criterion for the two odd denominators. On sufficiently large rectangles of bounded aspect ratio with an integral particle number, uniform flux minimizes the energy exactly when both sides are multiples of the denominator. For an admissible square this condition is automatic at $1/3$ and $1/5$. The factorization $4=2\cdot2$ allows the two circumferences in Theorem~\ref{th:1.1} to share the denominator.

There is also a local question behind \eqref{eq:1.6}. In classical lattice systems, regrouping interactions can expose positive local contributions~\cite{ref11}, although finite-range realizations of prescribed ground states have obstructions~\cite{ref12}. Semidefinite bounds on classical ground-state energies~\cite{ref13} and finite convergence in polynomial optimization~\cite{ref14} suggest asking which inequalities for spatial means admit a finite proof by squares. Appendix~\ref{sec:A} gives such a proof for every strict lower bound on a defect quotient under reflection symmetry and a finite-well hypothesis. We use a matrix version of positive trigonometric factorization~\cite{ref15,ref16}. The explicit magnetic inequalities require a separate calculation of the sign and size of the bound.

\noindent \textbf{Question.} Which fields give the smallest grand-potential excess per unit defect? At quarter filling the least expensive infinitesimal perturbation is a checkerboard. A small change of the mean flux lowers the quotient further. It remains open whether optimizing just these two parameters gives the infimum over all periods. At one fifth the analogous fourth-order correction has the opposite sign.

\subsection{Method and organization of the paper}\label{sec:1.4}

Two kinds of walks enter the proof. On the plane, a polynomial identity for the uniform hopping matrix expresses the departure from the reference dispersion in terms of short paths. We interpolate the occupied energy on the reference branches, keeping the signs of the mixed moments in the remainder. This makes it possible to bound the energy excess from below by a multiple of \eqref{eq:1.5} using a computer-assisted sum of squares.

On the torus, walks that wind around a cycle are the only source of twist dependence. The bulk bound first confines the minimizers to a region of strict convexity modulo gauge at fixed background twists. Averaging over the translations that preserve the cycle products in \eqref{eq:1.4} then reduces the problem to a two-by-two cell. There the current of an alternating perturbation samples Fourier coefficients of roughly half the order of those that enter the twist energy. Squaring the current gives the same exponential rate as the twist energy, so the sign in \eqref{eq:1.3} depends on the two prefactors.

Section~\ref{sec:2} gives the spectral preliminaries and deduces the two main theorems from three propositions. Section~\ref{sec:3} proves the quarter-filled bulk bound and computes the cost of a straight interface. Section~\ref{sec:4} transfers the bound to tori and open boxes. Section~\ref{sec:5} evaluates the winding currents and determines the minimizing twists. Section~\ref{sec:6} treats the odd denominators. Section~\ref{sec:7} gives the determinant argument at half filling and derives the obstruction to a two-sided local approximation. Section~\ref{sec:8} compares the quadratic and nonlinear defect quotients. Appendix~\ref{sec:A} proves the general result on local squares, Appendix~\ref{sec:B} gives the fifth-flux calculation, and Appendix~\ref{sec:C} details the response estimates used in Section~\ref{sec:8}.

\section{Preliminaries and proof of the main theorems}\label{sec:2}

\subsection{Trace per site and particle number}\label{sec:2.1}

We use \eqref{eq:1.1} also on the plane. Let $\tau$ denote the mean diagonal over a period cell of the plaquettes. For a polynomial in $H_A$ this diagonal is periodic since each closed walk contributes a product of plaquette phases. Uniform approximation on $[-4,4]$ extends the definition to continuous functions. Write $\nu_A$ for the probability measure defined by $\tau g(H_A)=\int g\,d\nu_A$. For $f_\mu(x)=\min(x-\mu,0)$ set
\begin{equation}\label{eq:2.1}
\Omega_\mu(A)=\tau f_\mu(H_A),\qquad
 e_A(\rho)=\sup_{\mu\in\mathbb R}\{\mu\rho+\Omega_\mu(A)\}.
\end{equation}
This is the energy obtained by filling the lowest fraction $\rho$ of the spectral measure, with partial occupation at the Fermi level if necessary. With $\tau$ replaced by the normalized matrix trace and $\rho V$ integral, the formula gives the sum of the lowest $\rho V$ eigenvalues divided by the volume $V$.

Fix $\mu_q$ in the first gap of $U_q$ for $q=3,4,5$ and put $\mu_2=0$. The reference has occupied density $1/q$. Evaluating the supremum for $A$ at the reference chemical potential gives
\begin{equation}\label{eq:2.2}
e_A(1/q)-e_{U_q}(1/q)\ge
 \Delta_q(A):=\Omega_{\mu_q}(A)-\Omega_{\mu_q}(U_q).
\end{equation}
A small uniform shift of the flux produces a defect of second order. If the first variation of $\Omega_{\mu_q}$ were nonzero, one sign of the shift would violate any lower bound proportional to $d_q$. We therefore choose $\mu_q$ at the stationary value in each gap.

\subsection{The reference bands and a test for spectral mass}\label{sec:2.2}

Let $T_q$ be the sum of the four straight transports of length $q$, each weighted by the product of the links along it. The uniform Harper operator~\cite{ref17,ref18} has dispersion given by the Chambers relation~\cite{ref19}
\begin{equation}\label{eq:2.3}
P_q(E)=2\cos(qk_x)+2\cos(qk_y),\qquad
 \begin{aligned}
 P_3(E)&=E^3-6E,\\
 P_4(E)&=E^4-8E^2+4,\\
 P_5(E)&=E^5-10E^3+(15-5\lambda)E,\qquad
 \lambda=2\cos(2\pi/5).
 \end{aligned}
\end{equation}
Indeed, in the gauge with upward links $e^{2\pi i x/q}$ and horizontal links one, the diagonal of the $q$-column Bloch matrix is $2\cos(k_y+2\pi j/q)$. Its horizontal seam carries $e^{iqk_x}$. Expanding the determinant gives \eqref{eq:2.3}, with one state per band per magnetic cell. Twists shift the momentum grids~\cite{ref20}. Cayley--Hamilton gives $P_q(H_{U_q})=T_q$ at the reference.

The first gaps for $q=3,4$ are $(-2,1-\sqrt3)$ and $(-\sqrt{4+\sqrt8},-\sqrt{4-\sqrt8})$, respectively. For $q=5$ the first gap contains $[-2.2,-2]$. In all three cases the competitor may have spectrum throughout the reference gap. To estimate the mass it places there, introduce the residual
\[
R_q=P_q(H_A)-T_q.
\]
Besides \eqref{eq:1.5} we use
\begin{equation}\label{eq:2.4}
\begin{aligned}
 d_2&=\langle1+\cos\Phi_f\rangle,\\
 d_3&=\tfrac12\langle|1+z_f+\bar z_g|^2\rangle_{f\sim g},\\
 d_5&=4\langle(\cos\Phi_f-\cos(2\pi/5))^2\rangle
           +\sum_{j=1}^2\langle|z_{f+e_j}-z_f|^2\rangle .
 \end{aligned}
\end{equation}
For $q=3$ the equilateral triangle identity shows that the edge penalty vanishes precisely when both endpoints equal the same nontrivial cube root of unity. For $q=4,5$ the onsite term first restricts each face to the two reference values, and the edge term forces the same choice on adjacent faces.

\Needspace{4\baselineskip}
\begin{lemma}[Gap test]\label{th:2.1}
If $q=3,4,5$ and $|P_q(x)|\ge4+\eta$ on an interval $I$, with $\eta>0$, then
\begin{equation}\label{eq:2.5}
\eta^2\nu_A(I)\le\tau R_q^2\le C_q d_q.
\end{equation}
\end{lemma}

\smallskip\noindent\textit{Proof.}\enspace On the spectral subspace of $H_A$ over $I$, the inequality $\|T_q\|\le4$ gives $\|R_q v\|\ge\eta\|v\|$. Compress $R_q^2$ to that subspace and take the trace per site. Cyclicity follows for finite-range covariant kernels by translating the starting point of each path in the cell sum, and extends to spectral projections in the associated finite tracial von Neumann algebra.

In a gauge fixed along a spanning tree of a square patch, the squared norm of a column of $R_q$ is a smooth function of finitely many plaquette phases. It vanishes at either constant reference. Sum the local terms of $d_q$ over a connected patch containing these phases and their neighbors. The sum has precisely these two zeros, each with positive definite angular Hessian. For $q=3$ this follows from the real linear independence of $is$ and $-i\bar s$ at $s=e^{\pm2\pi i/3}$. For $q=4,5$ the onsite terms suffice for the Hessian. Taylor's formula near the zeros and compactness elsewhere bound the squared column norm by a constant times the patch sum. Averaging proves \eqref{eq:2.5}.\qed

\subsection{Reduction to three propositions}\label{sec:2.3}

We now give the argument for the quarter-filled square. The energy in the first proposition is per site. The finite estimates use total energies.

\Needspace{4\baselineskip}
\begin{proposition}[Plane comparison]\label{th:2.2}
At the value $\mu_4$ specified in \eqref{eq:3.4}, with $-1.7558800<\mu_4<-1.7558798$, every periodic face field satisfies $\Delta_4\ge0.0011\,d_4$.
\end{proposition}

\Needspace{4\baselineskip}
\begin{proposition}[Localization and periods]\label{th:2.3}
Consider an $M\times N$ torus, $V=MN$, $q\mid V$, $q\in\{3,4,5\}$. Write $E$ for the sum of the lowest $V/q$ levels and $E_U$ for its minimum at $U_q$ over twists and orientations. Assume $\Delta_q\ge c_q d_q$ on the plane with $c_q>0$. If $n=\min(M,N)$ tends to infinity with $\max(M,N)/n$ bounded, then
\begin{equation}\label{eq:2.6}
E(A)\ge E_U-Ce^{-cn}.
\end{equation}
Every field with $E(A)\le E_U$ is within $Ce^{-cn}$ in maximum bond angle of a uniform reference, up to gauge, orientation and twists. Each minimizer admits a real bond increment about such a reference with horizontal and vertical periods dividing, respectively,
\begin{equation}\label{eq:2.7}
s_x=\frac q{\gcd(q,N)},\qquad
               s_y=\frac q{\gcd(q,M)}.
\end{equation}
The constants depend only on $q$, the bulk bound and the aspect bound. For $q=4$ on a square, the period assertion holds for every even $L\ge512$.
\end{proposition}

\Needspace{4\baselineskip}
\begin{proposition}[Winding energy]\label{th:2.4}
Let $L=2m\ge512$ with $m$ odd and $p=(m-1)/2$. Let $E_2$ be the minimum over bonds of period two in both directions, including twists. Then
\begin{equation}\label{eq:2.8}
0\le E_U-E_2\le540000\,r^m,\qquad
 \lim_{\substack{m\to\infty\\ m\ {\rm odd}}}
         r^{-m}(E_U-E_2)=C_\square .
\end{equation}
Each minimizer in this class lies within $3000\,r^p/p$ in maximum bond angle of the uniform family, allowing gauges and twists.
\end{proposition}

\smallskip\noindent\textit{Proof of Theorems~\ref{th:1.1} and~\ref{th:1.2}.}\enspace Equation \eqref{eq:2.2} and Proposition~\ref{th:2.2} prove \eqref{eq:1.6}. Vanishing of \eqref{eq:1.5} fixes the orientation by connectedness. For an even square, the uniform field itself admits a two-periodic gauge, given explicitly in Section~\ref{sec:5.1}. When $4\mid L$, \eqref{eq:2.7} leaves only constant increments, which change the twists. Otherwise it gives $E_*=E_2$, and Proposition~\ref{th:2.4} yields \eqref{eq:1.3}. The inequality $\kappa\le1/8$ proved in Section~\ref{sec:5.1} makes $C_\square$ strictly positive.\qed

\section{The bulk inequality at quarter filling}\label{sec:3}

\subsection{Interpolation on the two branches}\label{sec:3.1}

Terminating decimals in the certificates denote exact rational numbers. All file paths in the proofs are relative to the ancillary directory \mbox{\small\texttt{anc/}}.

Put $H=H_A$, $K=H^2-4I$, $D=12I+T_4$ and $R=K^2-D$. At the reference, $K^2=D$ and $8I\le D\le16I$. Thus, for each spectral value $z$ of $D$, the two reference values of $K$ are $\pm\sqrt z$. The lower band of $H$ comes from the positive branch of $K$. With $a=-\mu_4$, bipartite symmetry gives
\[
-\Omega_{-a}(A)=\tau g(K),\qquad
               g(x)=\tfrac12(\sqrt{4+x}-a)_+ .
\]
The two operators need not commute. We use the joint law of left multiplication by $K$ and right multiplication by $D$ on the trace Hilbert space with inner product $\tau(B^*C)$, in the unit vector $I$. In finite volume this assigns weight $|\langle v_x,w_z\rangle|^2/V$ to each pair of orthonormal eigenvectors. Denoting expectation by $\mathbb E$, we have
\begin{equation}\label{eq:3.1}
\mathbb E[x^iz^j]=\tau(K^iD^j),\qquad
 \mathbb E[x^iz^j(x^2-z)^2]=\tau(K^iR D^jR).
\end{equation}
The order of the factors in the second trace follows by applying the difference of the two commuting actions, with the first squared, to $I$. The resulting vector is $R$.

For $t=\sqrt z$ and $s=\sqrt{4+t}$ set
\[
S=\frac{s-a}{4},\qquad c=\frac1{16ts},\qquad
 b=\frac{c-S/(2z)}t,\qquad \ell=2tc-3zb.
\]
The cubic
\[
I_z(x)=(x+t)^2[c+b(x-2t)]
        =S+c(x^2-z)+bx^3+\ell x
\]
matches $g$ and $g'$ at both branches. On $-4\le x\le12$, $8\le z\le16$, put $u=(x-4)/8$, $v=(z-12)/4$. The scalar estimate we use is
\begin{equation}\label{eq:3.2}
\begin{aligned}
 g(x)&\le I_z(x)+10^{-6}p(u,v)(x^2-z)^2,\\
 p(u,v)&=32.67+86.92u-125.49u^2+72.73u^3-18.13u^4\\
       &\quad+(-45.41-30.78u+31.34u^2)v+34.68v^2 .
 \end{aligned}
\end{equation}
To check \eqref{eq:3.2}, write $x=y^2-4$ and $t=s^2-4$. On the zero branch divide the difference by $(x+t)^2$, and on the other by $(x-t)^2$, cancelling the tangent of $(y-a)/2$ there. After multiplication by $16st^3$ and $16st^3(y+s)^2$, respectively, the two polynomials to be tested are
\[
\begin{aligned}
 &t^2+[t-2s(s-a)](x-2t)+16st^3\,10^{-6}p(u,v)(x-t)^2,\\
 &(y+s)^2\big[t^2+[t-2s(s-a)](x+2t)
       +16st^3\,10^{-6}p(u,v)(x+t)^2\big]+4t^3 .
 \end{aligned}
\]
Their Bernstein coefficients after subdivision are nonnegative on $2.613\le s\le2.8285$ with $0\le y\le1.8$ and $1.7\le y\le4$, respectively, at both endpoints of the stated $a$ interval. Affinity in $a$ and continuity at the contacts give \eqref{eq:3.2}. The program \mbox{\small\texttt{tools/verify\_quarter\_eight.py}} checks these Bernstein coefficients and the identity \eqref{eq:3.6}.

Let a bar indicate the mean of a function of $z=12+2\cos u_1+2\cos u_2$ over independent uniform angles. Since $R=0$ at the reference and the odd powers of $K$ here have zero trace against functions of $D$ at that field, $-\Omega_{-a}(U_4)=\bar S$. Equation \eqref{eq:3.1} gives
\begin{equation}\label{eq:3.3}
\begin{aligned}
 10^6\Delta_4&\ge10^6(\bar S-\mathcal C)-\mathcal R,\\
 \mathcal C&=\tau[S(D)+c(D)R+b(D)K^3+\ell(D)K],\\
 \mathcal R&=\sum_{ij}p_{ij}\,\tau\!\left[
     ((K-4I)/8)^i R(T_4/4)^j R\right],
 \end{aligned}
\end{equation}
where $p_{ij}=[u^iv^j]p$. Taking absolute values of the coefficients at this stage would discard the correlations needed in Section~\ref{sec:3.3}.

\subsection{Long returns and the choice of slope}\label{sec:3.2}

Write $F(12+w)=\sum F_n w^n$ for each coefficient function in $\mathcal C$, and let $r_n=\binom n{n/2}^2$ for even $n$, zero otherwise. The count $r_n$ is the number of returns of length $n$ on the lattice of four-step transports. In particular $\bar F=\sum r_nF_n$. Define
\begin{equation}\label{eq:3.4}
b_*=\tfrac14\sum_{n\ {\rm odd}} r_{n+1}b_n,\qquad
                   8\bar c+48\bar b-16b_*=0 .
\end{equation}
The second equation determines $a$. Its left side is affine in $a$ and has opposite signs at $1.7558798$ and $1.7558800$.

To see the origin of this equation, temporarily replace the phase of each closed coarse walk by one. Keep the short paths that close a marked step. Write $C_1=\langle\cos\Phi_f\rangle$, $h=h_4$, and let
\[
t_I=\left\langle\cos(\Phi_1+\Phi_2+\Phi_3)+\sum_{j=1}^3\cos\Phi_j\right\rangle,
 \qquad \delta=\left\langle1-\cos\!\left(\sum_{j=1}^4\Phi_j\right)\right\rangle
\]
on straight strings of three and four faces, averaging over both axes. The triple cosine identity gives $|t_I|\le2h$ by Cauchy--Schwarz.

Only displacements in $4\mathbb Z^2$ contribute to a trace against powers of $T_4$. The diagonal of $K$ vanishes. The projected part of $R$ is diagonal with mean $8C_1$. The diagonal of $K^3$ has mean $48C_1+24h$. At axial distance four, divide the entry of $K^3$ by the straight transport. The resulting amplitude $B$ is $4$ plus the products over all nonempty consecutive intervals on either side of the step, conjugating the products on one side. Lengths one through four occur with multiplicities $8,6,4,2$, so
\[
\langle\Re B\rangle=-4C_1+6h+4t_I-2\delta .
\]
The marked terms have weight $4b_*$. Thus the coefficient of $C_1$ is exactly the left side of \eqref{eq:3.4}. Cancellation is essential since $C_1$ varies to first order under a uniform change of flux.

To control long walks that cross a dilute set of defects, let $A_w$ denote the sum of absolute winding numbers of a coarse return $w$ about the coarse squares. Each such square splits into four straight strips. For the closing phase $Z$ of $w$, telescoping the strip products yields
\[
\|Z-1\|_2\le4A_w\sqrt{2\delta},\qquad
             \langle1-\Re Z\rangle\le16A_w^2\delta .
\]
The norms include translates and rotations of the entire walk. The single-face parts of the two diagonals have norms bounded by $8\sqrt{h/2}$ and $48\sqrt{h/2}$, by pairing adjacent faces. Also $\|B\|_2\le13\sqrt{2h}$. For example, on one side of the step let $w_j=z_jz_{j+1}$. The even interval terms including the constant $2$ sum to $(1+w_2)+(1+w_1)(1+w_3)$, and the odd terms to $z_2+z_3+(z_1+z_4)(1+w_2)$. Pair the middle terms along the strip for their real parts and across the step for their imaginary parts. The triangle inequality then gives the factor $10+2\sqrt2<13$.

For $A_{n,j}=\sum_{|w|=n} A_w^j$ over returns, set
\[
\begin{aligned}
 B_0&=-24\left(b_0+4b_2+\sum_{n\ge4}r_n|b_n|\right)-56b_*,\\
 F_0&=16\sum_{n\ge4}A_{n,2}|S_n|,\\
 N_0&=\sum_{n\ge4}A_{n,1}(32|c_n|+192|b_n|+104|b_{n-1}|).
 \end{aligned}
\]
Keeping the nonnegative adjacent-pair part of the $K^3$ diagonal through order two and applying the preceding bounds thereafter gives
\[
\bar S-\mathcal C\ge
 B_0h+16b_*(2h-t_I)+(8b_*-F_0)\delta-N_0\sqrt{h\delta}.
\]
In millionths the four bounds are $10^6B_0\ge18900$, $10^6b_*\ge120$, $10^6F_0\le57$ and $10^6N_0\le1266$. The routine \mbox{\small\texttt{cubic()}} in \mbox{\small\texttt{tools/verify\_global\_sos.py}} computes the two area moments through length ten and uses $A_w\le n^2/16$ thereafter. On $|z-12|=11$ the functions $S,b,c$ have modulus less than two. From even order $42$ the omitted terms are bounded by $20000n^4(4/11)^n$, with successive ratio below $1/2$. The same series check encloses the root in \eqref{eq:3.4}. Since $450h+903\delta\ge1266\sqrt{h\delta}$, we obtain
\begin{equation}\label{eq:3.5}
10^6(\bar S-\mathcal C)\ge18450h+1920(2h-t_I).
\end{equation}

\subsection{The short paths}\label{sec:3.3}

The remaining inequality is finite. For the coefficients in \eqref{eq:3.2} it takes the form
\begin{equation}\label{eq:3.6}
\begin{aligned}
 &18450h+1920(2h-t_I)-\mathcal R-1100d_4\\
 &\hspace{2em}=\frac{1}{409600000000}
       \sum_{\nu=1}^{14}\langle v_\nu^*A_\nu v_\nu\rangle_{\rm sym}.
 \end{aligned}
\end{equation}
Here the average includes translations and the eight symmetries of the square. We describe the basis and the two exact checks of this identity.

List the paths of length eight from the origin to $(i,j)$ with $0\le j\le i<8$, $i+j\le8$ even, grouped by endpoint in lexicographic order. Order paths from the last step, with directions east, west, north, south. Choose horizontal links one and set the vertical links in column zero to one. Each path now has a character $z^k=\prod_f z_f^{k_f}$ obtained by recording the signed rows of faces swept out by its vertical steps. Keep the first occurrence of each character. In each parity of $s_k=\sum_f k_f$ take the first character $z^l$ as representative. For all other characters use the entries
\[
z^k-i^{s_k-s_l}z^l
\]
of $v_\nu$, with $i=\sqrt{-1}$ in the power. They vanish at both reference fields. A product of two paths with the same endpoint and opposite orientations is a closed walk.

The integer matrices in \mbox{\small\texttt{verification/quarter-eight.json}} have orders
\[
311,\ 294,\ 285,\ 248,\ 216,\ 138,\ 161,\ 131,\ 68,\ 96,\ 54,\ 41,\ 26,\ 6.
\]
Expanding the right side and grouping exponent differences up to translation, square symmetry and sign gives the same coefficients on both sides in all $2629$ classes. On the left the requisite inner products are those of $R$, $R(K-4I)$, $R(K-4I)^2$ and $T_4R$. For a positive integer pivot $a_0$, remaining column $v$ and trailing block $B$ of order $m$, the integer matrix $B-\lfloor vv^T/a_0\rfloor-mI$ lies below the Schur complement by the row-sum bound on the rounding error. All successive pivots are positive. The independent check in \mbox{\small\texttt{tools/audit\_quarter\_eight.py}} uses the other axial gauge and subtracts integer triangular squares from $10^{28}A_\nu$, leaving strictly diagonally dominant matrices with positive diagonal.

Combining \eqref{eq:3.3}, \eqref{eq:3.5} and \eqref{eq:3.6} gives $10^6\Delta_4\ge1100d_4$. This proves Proposition~\ref{th:2.2}.\qed

\Needspace{8\baselineskip}
\subsection{A prescribed straight interface}\label{sec:3.4}

\Needspace{4\baselineskip}
\begin{proposition}\label{th:3.1}
On an even square torus prescribe flux $\pi/2$ on $w$ consecutive columns of faces and $-\pi/2$ on the rest. If $E_D$ denotes the quarter-filled energy, then, uniformly in the twists as $w,L-w\to\infty$,
\begin{equation}\label{eq:3.7}
\frac{E_D-E_U}{2L}\longrightarrow\sigma_{\rm wall},
 \qquad 0.04843735<\sigma_{\rm wall}<0.04843767 .
\end{equation}
\end{proposition}

\smallskip\noindent\textit{Proof.}\enspace Cutting three seams opens the two regions into rectangles. Reflect the negative region and match gauges on the two open rectangles. Restoring the seams in the two operators gives a rank difference at most $12L$ after unitary conjugation.

For a polynomial, the trace difference divided by $L$ stabilizes once a walk sees at most one wall and cannot wind. Interlacing bounds the error of replacing $f_\mu$ by a polynomial $p$ by $12\|f_\mu'-p'\|_{L^1[-4,4]}$ in this normalization. Thus the grand-potential difference per length has a limit, uniformly in $\mu$ on compact intervals by equicontinuity.

In the canonical supremum \eqref{eq:2.1}, any fixed distance from the closed first gap costs order $L^2$ in the reference energy. Within the gap the reference attains its canonical value. Hence twice the tension is the maximum of the limiting difference over that gap.

To evaluate the limit take $L=8a$, $w=4a$ and zero twists. In the fiber of vertical momentum $v$, put $p=P_4(z)-2\cos(4v)$. The two four-column transfer matrices have determinant one and trace $p$. Applying Cayley--Hamilton to their $a$th powers gives the characteristic-polynomial ratio
\[
\frac{\det(z-H_D(v))}{\det(z-H_U(v))}
       =1-\frac{16\sin^2 v\,(z+2\cos v)^2}{p^2-4}.
\]
The ratio is independent of $a$, so the signed spectral measure is already the one for $a=1$. The two periodic eight-site chains have diagonal $2\cos(v+\pi k/2)$ with $k=(0,1,2,3,0,-1,-2,-3)$ and $k=(0,1,\ldots,7)$, respectively. It remains to average their trace difference in $v$ and maximize over the gap.

For the quadrature error, each trace of $f_\mu(H(v))$ is the infimum over $0\le Q\le I$ of $\operatorname{Tr}Q(H(v)-\mu I)$, whose second derivative in $v$ is at most $16$. Concavity after subtraction of $8v^2$ bounds the error of the periodic mesh of spacing $h$ between $-16h^2/12$ and $16h^2/24$. With $h=2\pi/16384$, the integer spectral bounds in \mbox{\small\texttt{tools/verify\_wall\_tension.py}} give \eqref{eq:3.7}.\qed

\section{From the plane to the torus}\label{sec:4}

\subsection{Localization without a gap assumption on the competitor}\label{sec:4.1}

\smallskip\noindent\textit{Proof of Proposition~\ref{th:2.3}.}\enspace Lift the torus bonds periodically to the plane. For every polynomial of degree less than $n=\min(M,N)$, its normalized finite trace equals the trace per site of the lift, since a shorter walk cannot wind. For the uniform field the occupied rank at every twist is $V/q$. The gap makes this rank constant and Bloch decomposition gives its average. Consequently $E_U/V\le e_{U_q}(1/q)$.

Convolve $f_{\mu_q}$ with an even smooth probability density supported on $[-\epsilon,\epsilon]$, obtaining $f_\epsilon$. By concavity $f_\epsilon\le f_{\mu_q}$, with equality outside the smoothing interval about $\mu_q$. Choose that interval inside the gap where $|P_q|\ge4+\eta$. Lemma~\ref{th:2.1} bounds the loss in the lifted trace by $\epsilon C_qd_q/\eta^2$. Fix $\epsilon$ so this is at most $c_qd_q/2$. The Chebyshev coefficients of $f_\epsilon$ decrease faster than any power. Comparing its two traces through degree $n-1$ gives, for each fixed $B>0$,
\begin{equation}\label{eq:4.1}
\frac{E(A)-E_U}{V}\ge \tfrac12 c_qd_q-O_B(n^{-B}).
\end{equation}
For a competing field, meaning $E(A)\le E_U$, the total defect therefore tends to zero faster than any power. Every face is close to a reference phase and adjacent faces must choose the same sign. For $q=3$ use the nondegenerate edge minima in Lemma~\ref{th:2.1}. Write $\Phi_f=\sigma 2\pi/q+F_f$ with this common sign. The sum of $F_f$ is a multiple of $2\pi$ because $q\mid V$, and its absolute value tends to zero. Hence it vanishes.

A periodic real bond increment with curl $F$ can now be chosen with norm at most $C(M+N)\|F\|_\infty$. Subtract each row mean, sum the remainder horizontally into the vertical bonds and sum the row means vertically with opposite sign into the horizontal bonds. The remaining flat field consists of a gauge and two twists. Absorb the two mean increments into the twists. This construction gives superpolynomial closeness in bond angle, which keeps the reference gap open on both the torus and the lift.

To improve the error, take $Y=(H-\mu_q I)/B_0$ with $B_0>4+|\mu_q|$. In the common gap regime $\|I-Y^2\|\le\rho<1$ and
\begin{equation}\label{eq:4.2}
f_{\mu_q}(H)=\frac{H-\mu_q I}{2}
       \left[I-Y\sum_{l\ge0}4^{-l}\binom{2l}{l}(I-Y^2)^l\right].
\end{equation}
The trace difference is now exponentially small, since the terms of degree less than $n$ still coincide. Substitution in \eqref{eq:2.2} gives $c_qd_q\le Ce^{-cn}$ for competing fields and proves \eqref{eq:2.6} after absorbing polynomial factors. Integrating the curl once more yields the asserted exponential proximity.

At fixed background twists write $a$ for the mean-zero increment. On real mean-zero variations $v$ orthogonal to gradients, the Fourier symbol of the curl gives
\begin{equation}\label{eq:4.3}
\|\operatorname{curl}v\|_2^2\ge
 4\sin^2\!\left(\frac{\pi}{\max(M,N)}\right)\|v\|_2^2 ,
\end{equation}
with unnormalized bond norms. The bulk bound applied to $sv$ at $s=0$ bounds the Hessian of the lifted total grand potential below by a positive multiple of $\|\operatorname{curl}v\|_2^2$. Continue each directed bond with opposite complex exponents on the two orientations. The series \eqref{eq:4.2} still converges in a fixed complex neighborhood. Cauchy's estimates bound the finite Hessian error at zero by $CVe^{-cn}\|v\|_\infty^2$ and the variation of the Hessian by $CV\|a\|_\infty\|v\|_\infty^2$. The occupied rank stays fixed there for real increments. Thus \eqref{eq:4.3} gives strict convexity modulo gradients on the entire ball containing the competing increments.

Translation through $s_x$ columns preserves the background gauge class because $e^{2\pi i Ns_x/q}=1$, and likewise for $s_y$ rows. All translates of a minimizing increment by this subgroup have equal energy. Their average stays in the ball and strict convexity implies that each differs from it by a gradient. The average has the periods \eqref{eq:2.7}.

\subsection{The explicit threshold for squares}\label{sec:4.2}

For $q=4$ one can obtain the needed radius before opening a gap in the competitor. Use \eqref{eq:3.2} directly on the even torus. Every trace in $\mathcal R$ involves at most sixteen steps, while order $l$ in the series for $\mathcal C$ involves at most $4l+6$. For $L\ge26$, the same Cauchy bounds as in Section~\ref{sec:3.2}, together with $|\ell|<160$ on the circle, $\|K\|\le12$ and $\|R\|\le160$, give
\begin{equation}\label{eq:4.4}
\frac{E_L(A)-E_U(L)}{L^2}\ge\frac{d_4}{2000}-\xi_L,\qquad
       \xi_L=10^5(4/11)^{\lceil(L-6)/4\rceil}.
\end{equation}
Using \eqref{eq:4.4} for a field of energy at most $E_U(L)$ gives $|\cos\Phi_f|\le b_L/2$ on each face and an upper bound $b_L^2/2$ on each edge penalty, where $b_L=2L\sqrt{2000\xi_L}$. For $L\ge512$,
\begin{equation}\label{eq:4.5}
4Lb_L\le10^{-8}L^{-2},\qquad
 10^{12}L^4\,2^{-\lceil(L-2)/4\rceil}<10^{-3}.
\end{equation}
It suffices to substitute $512$ through $515$ and compare successive values four apart. Thus the orientation is common, $|F_f|\le b_L$ and $L^2b_L<1$. The zero-sum argument excludes any shift of a constant field. The row construction, including removal of the means, gives $\|a\|_\infty\le4Lb_L$.

We compare the Hessians in two steps. First consider the finite and lifted energies at a uniform field. Put $W=K^2-12I$. Then $\|W\|\le4$. In a complex bond disk of radius $1/8192$ the change in $H$ has norm at most $8/8192$, so telescoping the quartic gives $\|W\|\le5$. In this disk the analytic continuation of the real grand-potential trace is the trace of
\begin{equation}\label{eq:4.6}
-\tfrac14\big(\sqrt{4+\sqrt{12+W}}+\mu_4\big)
                   \big[I+K(12+W)^{-1/2}\big].
\end{equation}
For real perturbations the second factor is twice the projection onto $K>0$. Expanding in $W$ on radius ten bounds each term by $60\cdot2^{-l}$. Terms with $4l+2<L$ have identical traces per site. By Cauchy's second derivative estimate on the two tails, the Hessians of the total energies differ in direction $v$ by at most
\[
10^{12}L^2\,2^{-\lceil(L-2)/4\rceil}\|v\|_\infty^2 .
\]
Next vary the field on the torus. The finite Hessian changes by at most $3000\|a\|_\infty\|v\|_2^2$ for $\|a\|_\infty\le2\cdot10^{-8}L^{-2}$. Take the rectangular contour around the occupied spectrum with vertices $-6\pm i$ and $-2\pm i$. It has length $12$. Its resolvents have norm at most four and change by at most $64\|a\|_\infty$. The first bond derivative has Hilbert--Schmidt norm $\sqrt2\|v\|_2$ and the second has trace norm at most $2\|v\|_2^2$. Telescoping the projection and response terms gives the coefficient $258+(12/(2\pi))\,2(32+512)<3000$.

Proposition~\ref{th:2.2}, weakened to $\Delta_4\ge d_4/2000$, and the quadratic term of $G$ give a lower bound $0.001\|\operatorname{curl}v\|_2^2$ for the lifted Hessian. By \eqref{eq:4.3} and \eqref{eq:4.5} this exceeds the sum of the two errors throughout the ball. The averaging argument of Section~\ref{sec:4.1} applies for every even $L\ge512$.\qed

\Needspace{8\baselineskip}
\subsection{Open boxes}\label{sec:4.3}

\Needspace{4\baselineskip}
\begin{corollary}\label{th:4.1}
Let $\Lambda$ be an open rectangle with arbitrary links, and $N_\Lambda$ a nearest integer to $|\Lambda|/q$. Sum the terms of $d_q$ supported inside $\Lambda$ with the same weights per site as in \eqref{eq:1.5} and \eqref{eq:2.4}, and denote the result by $D_{q,\Lambda}$. For $q=2,3,4,5$,
\begin{equation}\label{eq:4.7}
E_{N_\Lambda}(H_\Lambda)-|\Lambda|e_{U_q}(1/q)
       \ge c_qD_{q,\Lambda}-C|\partial\Lambda|,
\end{equation}
where $E_N$ sums the lowest $N$ levels and $c_q$ is the corresponding bulk constant in Proposition~\ref{th:2.2} or Theorems~\ref{th:6.1} and~\ref{th:7.1}.
\end{corollary}

\smallskip\noindent\textit{Proof.}\enspace Add seams and average over their two twists. This gives the plane trace of the periodic lift. At each twist the added bonds have trace norm $O(|\partial\Lambda|)$, which bounds the change of $\operatorname{Tr}f_{\mu_q}$ by its variational formula. The interior penalties are unchanged. Apply \eqref{eq:2.2} in its grand-potential form, allowing $O(1)$ for rounding the particle number.\qed

\section{Winding currents on the quarter-filled square}\label{sec:5}

\subsection{Three amplitudes in a two-by-two cell}\label{sec:5.1}

At the site $(l,j)$ take horizontal and vertical background links $(-1)^{lj}$ and $\exp(i\pi(l\bmod2)/2)$, respectively. Their plaquette product is $i$. Add to their arguments
\[
\frac{\alpha}{L}+x(-1)^j+\theta(-1)^{l+j},
 \qquad \frac{\beta}{L}+y(-1)^l,
\]
respectively. The twists $\alpha,\beta$ of the uniform background include the mean bond increments, so the full field has cycle products $e^{i(\alpha+Lx)}$ and $e^{i(\beta+Ly)}$ on the coordinate axes. Of the six mean-zero cell coordinates, three are site gradients. The independent curls of the three displayed amplitudes show that they span the quotient.

Put $d_x=\sin(2x)$, $d_y=\sin(2y)$, $\eta=\sin(2\theta)$ and $\mathbf d=(d_x,d_y,\eta)$. For $L=2m$ use the grids $a=(2\pi l+\alpha)/m$, $b=(2\pi j+\beta)/m$, and set $\sigma_x=\sin a$, $\sigma_y=\sin b$. Expanding the four-site determinant gives
\begin{equation}\label{eq:5.1}
\begin{aligned}
 p_{\mathbf d}(z)={}&z^4-[8-4(\sigma_xd_x+\sigma_yd_y)]z^2\\
 &+4\big[(\sigma_x-d_x)^2+(\sigma_y-d_y)^2
                  +2\eta(\sigma_x-d_x)(\sigma_y-d_y)\big].
 \end{aligned}
\end{equation}
Near zero amplitudes the lowest root stays separated. Its grid mean divided by four is the energy per site $e_m(\alpha,\beta,\mathbf d)$. At zero the root is $f(w)=-\sqrt{4+\sqrt w}$ with $w=12+2\cos(2a)+2\cos(2b)$.

For a single horizontal stripe use $d=\sin(2x)$ as the variable of differentiation for the curvature in \eqref{eq:1.3}. Write $s=\sin t$, $w=14+2\cos u-4s^2$ and
\begin{equation}\label{eq:5.2}
\begin{aligned}
 W(d)&=\sqrt{w-8sd-4(1-s^2)d^2},\\
 Z(u,t,d)&=-\sqrt{4-2sd+W(d)},\\
 \kappa&=\frac14\int_{[0,2\pi]^2}\partial_d^2Z(u,t,0)
                       \,\frac{du\,dt}{(2\pi)^2}.
 \end{aligned}
\end{equation}
Since $W''=-4(1-s^2)/W-16(s+(1-s^2)d)^2/W^3$, differentiation gives $\kappa\ge1/(20\sqrt{11})$. For the upper bound keep the occupied projection at zero amplitude as a trial projection at angle $x$. After subtraction of the linear term, the change in the hopping has norm at most $x^2$. The occupied fraction is $1/4$, so the curvature in $x$ is at most $1/2$, giving $\kappa\le1/8$. Numerically $\kappa\simeq0.05253889$.

In the plane average one can reverse either sine independently in \eqref{eq:5.1}. These changes reverse the corresponding stripe coordinate and $\eta$ together. The limiting Hessian is therefore diagonal with entries $\kappa,\kappa,\kappa_{\rm cb}$, where $\kappa_{\rm cb}>0$ by Proposition~\ref{th:2.2}.

\subsection{Two different Fourier orders}\label{sec:5.2}

Assume henceforth that $m$ is odd. The uniform energy is minimized at $\alpha=\beta=0$ modulo $\pi$. Indeed, doubling either grid permutes it into an $m$-point grid with twice the twist. Writing $\mathrm{Ch}_m(\cos t)=\cos(mt)$ for the Chebyshev polynomial, we see that the nodes $x_j=2\cos((2\pi j+\varphi)/m)$ satisfy $2\mathrm{Ch}_m(x_j/2)=2\cos\varphi$. Differentiating the grid mean of $f(C+x_j)$ with respect to $2\cos\varphi$ gives the divided difference of $f'(C+\cdot)$ at these nodes divided by $m$. Its sign is $(-1)^m$, since $(-1)^l f^{(l)}>0$ for $l\ge1$. Continuity handles coincident nodes.

Let $U_m=E_U(2m)/(4m^2)$ and define the twist cost and stripe current by
\[
\delta_m=e_m(0,\pi/2,0)-U_m,\qquad
 j_m=2\partial_{d_y}e_m(0,\pi/2,0).
\]
The derivative of the lowest root with respect to $y$ at zero is $\sin b\,h(w)$ with $h(w)=2(1+2/\sqrt w)/\sqrt{4+\sqrt w}$. Let $c_k^F(C)$ be the Fourier coefficient at $k$ of $F(C+2\cos v)$ in the convention $e^{ikv}$. A bar denotes the mean over $C=12+2\cos(2\pi l/m)$. Grid summation gives
\begin{equation}\label{eq:5.3}
\begin{aligned}
 \delta_m&=-\sum_{l\ge1,\ l\ {\rm odd}}\bar c_{lm}^{\,f},\\
 j_m&=\tfrac14\sum_{l\ge1,\ l\ {\rm odd}}\sin(l\pi/2)
     \big(\bar c_{(lm-1)/2}^{\,h}-\bar c_{(lm+1)/2}^{\,h}\big).
 \end{aligned}
\end{equation}
The factor $\sin b$ shifts an even frequency by one. This is how a current at order $(m-1)/2$ enters an energy comparison at order $m$.

\Needspace{4\baselineskip}
\begin{lemma}\label{th:5.1}
Let $D_0=\sqrt{96}$. If $k/m$ tends to a positive finite limit, then, uniformly in a shift of the averaging grid,
\begin{equation}\label{eq:5.4}
\bar c_k^{\,h}\sim\frac{(-r)^k}{\pi k},\qquad
 \bar c_k^{\,f}\sim\frac{D_0(-r)^k}{16\pi k^2}.
\end{equation}
\end{lemma}

\smallskip\noindent\textit{Proof.}\enspace Put $D(x)=\sqrt{x^2-4}$ and $R(x)=(x-D(x))/2$. For $k\ge1$ deform the Fourier contour to the cut of the square roots. The jump gives
\begin{equation}\label{eq:5.5}
c_k^F(C)=\frac{(-1)^k}{\pi}\int_0^\infty
       \frac{-\Im F(-s+i0)}{D(C+s)} R(C+s)^k\,ds .
\end{equation}
The two densities are $2s^{-1/2}+O(s^{1/2})$ for $h$ and $s^{1/2}/4+O(s^{3/2})$ for $f$. The maximum of $R(12+2\cos u+s)$ is $R(10)=r$ at $(\pi,0)$. Since $(\log R)'=-1/D$, the substitution $v=\sqrt{k}(u-\pi)$, $t=ks$ gives the limiting weight $\exp[-(v^2+t)/D_0]$ after division by $r^k$. A density $b s^\nu$ contributes
\[
(-r)^k\frac{bD_0^{\nu+1/2}\Gamma(\nu+1)}{2\pi^{3/2}}
                 k^{-\nu-3/2}.
\]
The rescaled mesh spacing is $2\pi\sqrt{k}/m\to0$. A Gaussian bound on a fixed neighborhood controls all shifted sums, and outside that neighborhood one keeps one factor $R(C+s)$ for integrability and bounds the rest by $(r-\epsilon)^{k-1}$. Substitution proves \eqref{eq:5.4}.\qed

In particular, for $p=(m-1)/2$,
\begin{equation}\label{eq:5.6}
\delta_m\sim\frac{D_0 r^m}{16\pi m^2},\qquad
 j_m\sim\frac{(1+r)(-r)^p}{4\pi p},\qquad
 \frac{j_m^2}{\delta_m}\longrightarrow R_0=\frac{2\sqrt6}{\pi}.
\end{equation}
Already one stripe gives a direct counterexample. At twists $(0,\pi/2)$ use the unperturbed occupied projection as a trial state with $y=-2j_m$. The energy per site is at most $U_m+\delta_m+yj_m+y^2/4=U_m+\delta_m-j_m^2$. Since $R_0>1$, this is strictly below $U_m$ for large odd $m$. To determine the \emph{optimal} gain we must let both stripes and both twists vary.

\subsection{Optimization over the cell and the twists}\label{sec:5.3}

\smallskip\noindent\textit{Proof of Proposition~\ref{th:2.4}.}\enspace By Proposition~\ref{th:2.3} the two-periodic minimum equals the unrestricted one, so every minimizer under consideration admits the averaged representative of Section~\ref{sec:4}. We first bound its amplitudes uniformly in the twists. Use orthonormal coordinates per site $(x,y,z)$ on transverse increments by putting the checkerboard coefficients $z/\sqrt2$ and $-z/\sqrt2$ on horizontal and vertical bonds. A gauge change gives $\theta=\sqrt2 z$ in \eqref{eq:5.1}. Projection to these coordinates increases the maximum bond norm by at most two. The three squared curl multipliers are $4,4,8$, so Section~\ref{sec:4.2} bounds the Hessian per site below by $0.003I$ along the segment to a projected minimizer.

Write $t_m=r^p/p$. The absolute derivatives at zero in the three coordinates are bounded by $2t_m,2t_m,t_m$, uniformly in both twists. For the stripes we need the two orders $k=p,p+1$ in \eqref{eq:5.5}. On $0<s<1$ the density is at most $3/\sqrt s$ and the denominator at least nine. Since
\[
R(12+2\cos u+s)^k
 \le r^k\exp\!\left[-\frac{k}{15}\left(s+\frac{4|u-\pi|^2}{\pi^2}\right)\right],
\]
the angular Gaussian has grid mean at most $2/m+\sqrt{15\pi}/(4\sqrt k)<4/\sqrt k$. Integrating in $s$ gives at most $3r^k/k$ for $p\ge128$. The remaining integral is at most $2R(11)^{k-1}\le r^k/k$. Higher odd windings contribute at most $6r^{p+m}$ by the bound $|c_k^h|\le2r^{k-1}$.

For the checkerboard derivative the prefactor $\sin a\sin b$ requires both Fourier indices in the doubled angles to have absolute value at least $p$. On the complex strip of half-width $3/2$ in both angles, $|f'(w)|<1$. The differentiated grid mean in $\eta$ is thus bounded by $16e^{-3p}$, and $32\sqrt2 e^{-3p}\le t_m$.

The gradient norm is at most $3t_m$. Strong convexity and stationarity give a coordinate norm at most $1000t_m$ and an energy gain per site at most $1500t_m^2$ over the uniform field at the same twists. This proves the bond estimate and, on multiplying by $4m^2$ and using $m/p\le3$, $1/r<10$, the upper bound in \eqref{eq:2.8}.

To compute the leading term, put $S_{\alpha,\beta}=\sin^2\alpha+\sin^2\beta$. The same grid selection as in \eqref{eq:5.3}, now with both twists free, gives uniformly for $|\mathbf d|=O(|j_m|)$
\begin{equation}\label{eq:5.7}
\begin{aligned}
 e_m(\alpha,\beta,\mathbf d)-U_m
  ={}&\delta_m S_{\alpha,\beta}
      +\tfrac12j_m(d_x\sin\alpha+d_y\sin\beta)\\
     &+\tfrac12\kappa(d_x^2+d_y^2)+\tfrac12\kappa_{\rm cb}\eta^2
        +o(\delta_m).
 \end{aligned}
\end{equation}
For the uniform part, all harmonics beyond the first axial ones have total absolute index at least $2m$ in the doubled angles and contribute $O(e^{-3m})$. For a stripe the corresponding threshold is $p+m$. The checkerboard derivative is $o(|j_m|)$ by the preceding bound. The Hessian at zero converges uniformly to the plane Hessian and the third derivatives stay bounded by the gap. These estimates justify \eqref{eq:5.7} on the full range of minimizing amplitudes by \eqref{eq:5.6}.

Completing the two stripe squares leaves $(1-R_0/(8\kappa))\delta_m S_{\alpha,\beta}+o(\delta_m)$. Since $\kappa\le1/8$ and $R_0>1$, the coefficient is negative. The minimum occurs to leading order at $S_{\alpha,\beta}=2$, with equal contributions from the two stripes. Hence
\[
E_U-E_2=4m^2\cdot2\delta_m
      \left(\frac{R_0}{8\kappa}-1+o(1)\right).
\]
Equation \eqref{eq:5.6} gives exactly \eqref{eq:1.3}.\qed

\Needspace{4\baselineskip}
\begin{corollary}[Optimal twists]\label{th:5.2}
In the background gauge of Section~\ref{sec:5.1}, if $L=4n\ge512$ the minimizing twists satisfy $\cos\alpha=\cos\beta=(-1)^{n+1}$. For sufficiently large odd $m$ the minimizing pairs on the $2m$ square are precisely $\{\pi/2,3\pi/2\}^2$. At each orientation there is one gauge class per pair, and the four classes in the latter case are translates.
\end{corollary}

\smallskip\noindent\textit{Proof.}\enspace For $L=4n$ the doubled grids reduce to $n$ nodes with shifts $\alpha,\beta$. Apply the divided-difference sign in Section~\ref{sec:5.2}. For odd $m$ put $\mathbf d=j_m u$ and divide \eqref{eq:5.7} by $\delta_m$. Convergence holds in $C^2$ on bounded $u$ sets. Indeed, two twist derivatives introduce at most quadratic factors in the winding numbers in the exponentially small tails, and the gap bounds the band derivatives through order five in the Taylor remainder.

The four limiting minima are nondegenerate by completion of squares. The finite energy is strictly convex in a small coordinate ball about each one. By \eqref{eq:5.1} the grid reflections $\alpha\mapsto\pi-\alpha$, $\beta\mapsto\pi-\beta$ preserve the spectrum for fixed amplitudes. Uniqueness in each ball fixes the twists exactly. Single-site translations interchange the four balls by \eqref{eq:1.4}. The stripe coefficients are nonzero and their signs distinguish the four flux patterns.\qed

\section{One third and one fifth}\label{sec:6}

At odd denominators the same translation argument can leave a full column of independent phases. A difference from the quarter-filled square is that the leading current in this column has the same nonzero norm at every twist.

\Needspace{4\baselineskip}
\begin{theorem}[Odd denominators]\label{th:6.1}
There are stationary chemical potentials
\[
\begin{aligned}
 -1.30170168&<\mu_3<-1.30170167,\\
 -2.063411937079554533&<\mu_5<-2.063411937079554532
 \end{aligned}
\]
for which every periodic plane field satisfies
\begin{equation}\label{eq:6.1}
\Delta_3\ge0.001\,d_3,\qquad
       \Delta_5\ge9.999\cdot10^{-6}\,d_5.
\end{equation}
For each $q=3,5$ the only periodic minimizers at filling $1/q$ are the two fields $U_q$. On sufficiently large rectangles of bounded aspect ratio with $q\mid MN$, uniform flux minimizes exactly when $q\mid M$ and $q\mid N$. In that case every minimizer has uniform flux and both straight cycle products are $-1$.

Otherwise interchange axes if needed and write $M=qa$, $N=qk+r$, $1\le r<q$. Let $c$ be the leftmost critical point of $P_q$ and $R\in(0,1)$ solve $R+R^{-1}=P_q(c)-2$. With $C_{q,r}$ and $\kappa_{q,r}$ defined in Section~\ref{sec:6.2}, the unrestricted minimum $E_*$ satisfies
\begin{equation}\label{eq:6.2}
\frac{E_U-E_*}{MN}
     =\frac{qC_{q,r}^2}{4\kappa_{q,r}}\,\frac{R^{2k}}{k^2}
       (1+O(k^{-1})),\qquad C_{q,r}\ne0,\quad\kappa_{q,r}>0 .
\end{equation}
\end{theorem}

\subsection{A common interpolation formula}\label{sec:6.1}

Use the joint law of $H,T_q$ from \eqref{eq:3.1}, with variables $x,t$. Sublattice symmetry preserves this law under $(x,t)\mapsto(-x,-t)$. For $P=P_q$, $a=-\mu_q$ and $g(x)=(x-a)_+$ we have $-\Omega_{\mu_q}=\mathbb E g(x)$. Only the largest root $y=y(t)$ of $P(y)=t$ lies above $a$. Consequently
\begin{equation}\label{eq:6.3}
\begin{aligned}
 I_t(x)&=\left(\frac{P(x)-t}{x-y}\right)^2[c_y+b_y(x-y)],\\
 c_y&=\frac{y-a}{P'(y)^2},\qquad
 b_y=\frac{1-(y-a)P''(y)/P'(y)}{P'(y)^2}
 \end{aligned}
\end{equation}
interpolates both $g$ and its derivative at every root. The degrees are five and nine. With $u=x/4$, $v=t/4$ the signed estimate on $[-4,4]^2$ is
\begin{equation}\label{eq:6.4}
\frac{g(x)+g(-x)-I_t(x)-I_{-t}(-x)}2
       \le10^{-6}p_q(u,v)(P(x)-t)^2 ,
\end{equation}
where
\[
\begin{aligned}
 p_3&=-2474+6980u^2-7254u^4+2681u^6-1439uv+611u^3v+165v^2,\\
 p_5&=-35.122+296.250u^2-460.673u^4+214.473u^6-6.061uv+0.802v^2 .
 \end{aligned}
\]
Thus the remainder in millionths is bounded above by
\begin{equation}\label{eq:6.5}
\mathcal R_q=\sum_{ij}[u^iv^j]p_q\,4^{-i-j}\tau(H^iR_qT_q^jR_q).
\end{equation}
At one third, the sum over the nine three-step paths to a neighbor has, after the subtraction in $R_3$, amplitude $1+z+\bar w$ relative to the direct link. The three paths to a displacement of type $(2,1)$ have relative sum $1+z+zw$ up to orientation. Squaring the twelve entries gives $\tau R_3^2=24d_3$. Write $b(t)=b_y$, $k(t)=c_y+yb_y$ and $S(t)=(y-a)/3$. A bar now denotes the mean at $t=2\cos u_1+2\cos u_2$. Choose $a$ by $\bar k=b_*=\overline{tb}/4$. This cancels the single-face contribution just as in \eqref{eq:3.4}.

Let $\delta$ and $\xi$ denote the means of one minus the real part of the plaquette product over a straight triple and a three-by-three square, respectively. Setting each coarse closing phase to one gives
\[
\mathcal C_0=\bar S+4b_*(4d_3-2\delta)
\]
for the interpolant trace. The fourth power contributes the diagonal correction $D_{xx}=2\sum_{f\ni x}(\cos\Phi_f+1/2)$, and the fifth the axial correction of mean $-2\langle\cos\Phi_f+1/2\rangle+4d_3-2\delta$.

To evaluate the slope, put $z=y^2-4$ and write $F_n=[t^n]F(t)$. Differentiating the cubic gives $k=(2y-az/2)''$, $b=(z/2-ay)''$ and
\[
F_{n+2}=\frac{9n^2-\ell}{288(n+1)(n+2)}F_n,\qquad
 (F,\ell)=(y,1),(z,4),
\]
with $(y_0,y_1)=(\sqrt6,1/12)$ and $(z_0,z_1)=(2,\sqrt6/6)$. The even return counts $r_n=\binom n{n/2}^2$ give $\bar k=\sum r_n k_n$ and $4b_*=\sum_{n\ge2}r_n b_{n-1}$. The rational summation in \mbox{\small\texttt{tools/verify\_third.py}} uses return lengths through $146$ and an enclosure of width $10^{-30}$ for $\sqrt6$. Even with weight $4^nn^4$, the two-step ratio for each separate Taylor majorant is bounded by $(n+1)(1+2/n)^4/(2n)<3/5$ for $n\ge146$, giving tails below $10^{-12}$. At $a=1.30170167$ and $1.30170168$ the affine function $\bar k-b_*$ has signs $-$ and $+$, respectively, and $6457\le8\cdot10^6 b_*\le6458$ throughout this interval.

It remains to restore the closing phases $Z$. For a return $w$ of winding area $A_w$ as in Section~\ref{sec:3.2}, $\langle1-\Re Z\rangle\le A_w^2\xi$. Pairing adjacent faces gives $\langle D_{xx}^2\rangle\le32d_3$, so the diagonal error costs at most $2A_w^2\xi+8d_3$ by $u|D_{xx}|\le2u+D_{xx}^2/4$ for $u=1-\Re Z$. For the marked axial entry a $24$-dimensional Gram form in the six adjacent plaquette phases and $Z$ bounds the mean error from above by $3A_w^2\xi/5+9(d_3+\delta)/4$.

Let $J_n$ count returns of length $n$ left nonempty after cyclic cancellation, and let $Q_n$ sum their squared winding areas. Enumerating the reduced returns through length $14$ and using $A_w\le j^2/16$ for larger reduced lengths $j$ gives the componentwise bounds
\[
\begin{aligned}
 10^6\sum Q_n(|S_n|,|k_n|,b_{n-1})&\le(230,128,772),\\
 10^6\sum J_n(|k_n|,b_{n-1})&\le(54,378).
 \end{aligned}
\]
The sums run over even $n\ge4$. The recurrence gives $b_{n-1}>0$ through $n=146$ and thereafter since $(1-1/146)z_{147}>2ay_{147}>0$ and $z_{j+2}/y_{j+2}\ge(1-j^{-2})z_j/y_j$ for odd $j\ge147$. Thus $10^6(\mathbb E I_t(x)-\mathcal C_0)\le950\xi+1285d_3+851\delta$. Together with \eqref{eq:6.4} this yields
\[
10^6\Delta_3\ge5606\delta-14201d_3-950\xi-\mathcal R_3 .
\]
After subtraction of $1000d_3$, the right side is a sum of nine positive Gram forms on six-step paths. The two Gram identities, for the marked entry and the six-step paths, have $58$ and $110$ coefficient classes, respectively. Their matrices are stored in \mbox{\small\texttt{verification/third-gram.json}}. Both checks use the reduction of Section~\ref{sec:3.3} with $1+s+s^2=0$ in place of $s^2=-1$.

At one fifth the long returns leave several independent short-path amplitudes. We keep their squared norms in the polynomial to be tested. Appendix~\ref{sec:B} proves the second inequality in \eqref{eq:6.1}, including the choice of the slope. The fixed-density conclusions follow from \eqref{eq:2.2} and the zeros of \eqref{eq:2.4}.

\subsection{The surviving column current}\label{sec:6.2}

By Proposition~\ref{th:2.3} only constant increments survive if both lengths are multiples of $q$. To determine the uniform twists, let $z(s)$ be the least root of $P_q(z)=s$. Lagrange inversion at $z_1=z(s)$ gives, in terms of the remaining roots $z_i$,
\[
[h^j]z(s+h)=\frac1j [x^{j-1}]
              \prod_{i=2}^q(z_i-z_1-x)^{-j}>0,\qquad j\ge1.
\]
The sign uses odd $q$. The divided-difference argument of Section~\ref{sec:5.2} therefore minimizes each cosine grid at twist $\pi$.

Now let $q\nmid N$. The periods in \eqref{eq:2.7} are $(q,1)$. The mean-zero horizontal increment is a gradient. There remain $q$ vertical angle increments $\vartheta_j$, with $\sum_j \vartheta_j=0$. Use the positive orientation and the gauge with vertical angles $2\pi j/q+\beta/N$ before adding $\vartheta_j$. The uniform blocks have parameter
\[
s=2\cos u+2\cos(qv),\qquad
 u=(2\pi l+\alpha)/a,\qquad v=(2\pi n+\beta)/N .
\]
For $w=v+2\pi j/q$ define $D_{-1}=0$, $D_0=1$ and
\[
D_h=(z-2\cos(w+2\pi h/q))D_{h-1}-D_{h-2},\qquad
 -2\sin w\,D_{q-1}=\sum_{\ell=1}^q A_\ell(z)\sin(\ell w).
\]
The cofactor formula gives the derivative of $z(s)$ in column $j$ by dividing this last expression by $P_q'(z)$. Projection to mean zero removes the $q$th harmonic. Put
\begin{equation}\label{eq:6.6}
C_{q,r}=\frac{A_r(c)-RA_{q-r}(c)}
                 {2\pi q\sqrt{-2P_q''(c)}} .
\end{equation}
For $q=3$ we have $c=-\sqrt2$, $A_1(c)=2$, $A_2(c)=2\sqrt2$ and $R+R^{-1}=4\sqrt2-2$. For $q=5$, $c=-\sqrt{3+\sqrt{6+\lambda}}$, and the first four coefficients are
\[
-2z^4+14z^2-8+4\lambda,\quad -2z^3+(8-2\lambda)z,\quad
 -2z^2+4-2\lambda,\quad -2z .
\]
At $c$, the first lies between $10$ and $11$, the fourth between $4$ and $5$, and the middle two have opposite signs. Since $R<1/21$ for $q=5$ and $R<1/\sqrt2$ for $q=3$, \eqref{eq:6.6} is nonzero for every residue in both cases.

The current contains two factors of order $k^{-1/2}$, one from a square-root singularity and the other from the horizontal average. The inverse branch from the lowest band has its first singularity at $s_*=P_q(c)$. All critical values are real, and the lowest root remains simple for $s<s_*$. Near $s_*$ the singular part of $1/P_q'(z(s))$ is $[{-2P_q''(c)}(s_*-s)]^{-1/2}$. Put $\tau(u)=\operatorname{arcosh}((s_*-2\cos u)/2)$. The Fourier coefficient at $h>0$ of $A_\ell(z)/P_q'(z)$ in $qv$ is therefore
\[
\frac{e^{-h\tau(u)}}{\sqrt h}
 \left(\frac{A_\ell(c)}
 {\sqrt{-2P_q''(c)}\sqrt{2\pi\sinh\tau(u)}}+O(h^{-1})\right).
\]
This follows by expanding at the outer branch point $e^{iqv}=e^{\tau(u)}$ and using the coefficients of $(1-x)^{-1/2}$, with the next jump of order $1/2$. The horizontal average supplies the second factor $h^{-1/2}$ since $\tau(u)=\tau(0)+u^2/(2\sinh\tau(0))+O(u^4)$. For $h=k,k+1$ the shifted mesh has length $a\asymp h$. Its error in the Gaussian average is $O(a^{-2}\sqrt h)$ by the integrated second derivative bound, uniformly in $\alpha$.

At the first surviving vertical frequency $N$, the two terms $qk+r$ and $q(k+1)-(q-r)$ have opposite sine signs. Higher multiples of $N$ are exponentially smaller. Hence the projected gradient of the energy per site is
\begin{equation}\label{eq:6.7}
g_j=C_{q,r}\frac{R^k}{k}\sin(\beta+2\pi rj/q)+O(R^k/k^2).
\end{equation}
Let $\kappa_{q,r}$ be the eigenvalue of the plane energy Hessian on this real sine-cosine subspace, with the ordinary Euclidean norm on the $q$ column angles. The Hessian is circulant by translation invariance and positive on mean-zero increments by \eqref{eq:6.1}. For $q=3$ expansion of $d_3$ gives $\kappa_{3,r}\ge9/4000$. The sine vector has squared norm $q/2$ at every twist. The Hessian comparison of Section~\ref{sec:4.1} gives a gain $\frac12g^TK^{-1}g+O(e^{-cn}\|g\|^2)$ at the minimizing background, where $K$ is the plane Hessian restricted to mean zero. Conversely, the trial increment $-K^{-1}g$ at the best uniform twists gives the same leading gain. Substitution of \eqref{eq:6.7} proves \eqref{eq:6.2} and Theorem~\ref{th:6.1}.\qed

\section{Half filling}\label{sec:7}

\subsection{A determinant inequality}\label{sec:7.1}

At $\pi$ flux the two bands $\pm2\sqrt{\cos^2 k_x+\cos^2 k_y}$ meet at zero. The reference itself has positive spectral mass in every neighborhood of the chemical potential, while its defect vanishes. Lemma~\ref{th:2.1} cannot give the smoothing estimate used in \eqref{eq:4.1}. Instead we compare determinants at each positive imaginary frequency. Their deficits all have the same sign, so the high frequencies alone give a lower bound.

\Needspace{4\baselineskip}
\begin{theorem}[Half-filled stability]\label{th:7.1}
For every periodic plane field,
\begin{equation}\label{eq:7.1}
\Delta_2=e_A(1/2)-e_{U_2}(1/2)\ge c_2d_2,\qquad
          c_2=\frac{9\pi-28}{15\sqrt5\,\pi}>\frac1{400}.
\end{equation}
On an $M\times N$ torus with both lengths even and at least four, the energy excess above the best uniform $\pi$ field is at least $c_2MN d_2$. The unique minimizing gauge class has plaquette products $-1$ and straight cycle products $(-1)^{M/2-1}$ and $(-1)^{N/2-1}$.
\end{theorem}

We prove a matrix version. Let the torus have dimension $d\ge2$, lengths $L_j=2m_j\ge4$ and hoppings $a_j U_{x,j}$ with $a_j>0$ and $U_{x,j}\in U(r)$. Let $W_{x,jk}$ be the plaquette product of the unitary links, and set
\[
\Omega=\sum_j a_j-\min_j a_j,\qquad
 \mathcal D=\tfrac12\sum_{x,j<k}a_j^2a_k^2\|I+W_{x,jk}\|_F^2 .
\]
Use unnormalized traces and Frobenius norms. Let $H_\pi$ have products $-I$ on faces and $(-1)^{m_j-1}I$ on straight cycles in direction $j$. For example take the link sign $(-1)^{\sum_{k<j}x_k}$ with the extra sign $(-1)^{m_j-1}$ on the last seam of direction $j$.

\Needspace{4\baselineskip}
\begin{theorem}[Determinant deficit]\label{th:7.2}
For $\ell_t(H)=\log|\det(tI+iH)|$ and every $t>0$,
\begin{equation}\label{eq:7.2}
\ell_t(H_\pi)-\ell_t(H)\ge b_\Omega(t)\mathcal D,\qquad
 b_\Omega(t)=\frac2{t^4}
       \left(\frac{(t^2-5\Omega^2)_+}{t^2+5\Omega^2}\right)^2.
\end{equation}
The total half-filled energy excess is at least $c_2\mathcal D/\Omega^3$.
\end{theorem}

\smallskip\noindent\textit{Proof.}\enspace Fix a direction $j$ and cut along two opposite seams. The crossing bonds form a matching and can be gauged to $aI$, $a=a_j$. In reflected coordinates the two halves have matrices $A,B$ with cross term $aP$, where $P$ projects onto their boundary layers. The reflected children replace $(A,B)$ by $(A,-A)$ and $(-B,B)$. The mean defect of the children is $\mathcal D-\mathcal D_c$, where $\mathcal D_c$ counts faces across the two cuts.

On the boundary space put $X=aP(tI+iA)^{-1}P$ and $Y=aP(tI-iB)^{-1}P$. The Schur determinant formula cancels the half determinants. If $J_c$ denotes the mean of the two child log determinants minus the parent value, we obtain
\begin{equation}\label{eq:7.3}
\begin{aligned}
 J_c&=-\tfrac12\log\det(I-Z^*Z)
          \ge\frac{\|X-Y\|_F^2}{2(1+a^2/t^2)^2},\\
 Z&=(I+YY^*)^{-1/2}(X-Y)(I+X^*X)^{-1/2}.
 \end{aligned}
\end{equation}
Indeed, put $Q_X=\begin{pmatrix}I\\X\end{pmatrix}(I+X^*X)^{-1/2}$ and define $Q_Y$ analogously. These graph isometries satisfy $(Q_Y^*Q_X)^*(Q_Y^*Q_X)=I-Z^*Z$. Use $-\log(1-u)\ge u$ and $\|X\|,\|Y\|\le a/t$.

Choose the opposite cuts maximizing $\mathcal D_c$ among parallel pairs. Starting separately from each seam, trivialize the normal links into both open halves. At depth $h$ let $\eta_h$ be the Frobenius norm of the sum of the opposite transverse Hamiltonians $V_{h,-}+V_{h,+}$, in direct sum over the two seams. Then
\[
a^2\eta_0^2=4\mathcal D_c,\qquad
                 \eta_h\le(2h+1)\eta_0 .
\]
The first identity counts the two orientations of each transverse bond. For the second, write the sum of the end layers of an interval of $2h+2$ layers as an alternating sum of $2h+1$ consecutive pair sums. Each pair in the direct sum has norm at most $\eta_0$ by maximality.

The diagonal boundary resolvents satisfy the Schur recursion
\[
G_{h,\pm}=(tI+iV_{h,\pm}+a^2G_{h+1,\pm})^{-1},\qquad G_{m_j,\pm}=0 .
\]
Let $R_h$ be the direct-sum norm of $G_{h,-}-G_{h,+}^*$ in Frobenius norm. Then $\|X-Y\|_F\ge aR_0$ and $R_h\le t^{-2}(\eta_h+a^2R_{h+1})$. For $s=\Omega^2/t^2\le1/5$, the inverse norms at depth zero are bounded by $t(1+3s)$. Using the reverse triangle inequality at that depth gives
\[
t^2(1+3s)^2R_0\ge\eta_0-a^2R_1,\qquad
 a^2R_1\le\eta_0\sum_{h\ge1}(2h+1)s^h
              =\eta_0\frac{s(3-s)}{(1-s)^2}.
\]
Substitute in \eqref{eq:7.3} and use
\[
\frac{1-5s+2s^2}{(1-s)^2(1+s)(1+3s)^2}
                          \ge\frac{1-5s}{1+5s}.
\]
This proves $J_c\ge b_\Omega(t)\mathcal D_c$, also for smaller $t$ by \eqref{eq:7.3}.

To pass from the selected cut to the whole volume, maximize $\ell_t(H)+\lambda\mathcal D(H)$ for $\lambda<b_\Omega(t)$ on the compact space of links. A maximizer with positive defect would admit a direction and maximal cut for which the average gain is at least $(b_\Omega(t)-\lambda)\mathcal D_c>0$. Thus all plaquettes of a maximizer are $-I$. Reflecting successively in each direction preserves maximality and fixes its straight cycles. The $m_j-1$ internal steps are retraced with a minus sign at each step. Earlier transverse cycles are unchanged since their lengths are even. Dividing the links by the scalar reference signs now gives a flat connection with trivial cycles, hence a pure gauge. Let $\lambda$ increase to $b_\Omega(t)$ to obtain \eqref{eq:7.2}.

Bipartite symmetry gives $E(H)=-\operatorname{Tr}|H|/2$. Integrating the scalar identity $\int_0^\infty\log(1+x^2/t^2)\,dt=\pi|x|$ yields
\[
\begin{aligned}
 E(H)-E(H_\pi)&=\frac1\pi\int_0^\infty
         [\ell_t(H_\pi)-\ell_t(H)]\,dt\\
 &\ge\frac{\mathcal D}{\pi}\int_0^\infty b_\Omega(t)\,dt
 =\frac{c_2}{\Omega^3}\mathcal D .
 \end{aligned}
\]
At equality of the energies the determinant deficit vanishes at every frequency. Each cut then has $X=Y$ by \eqref{eq:7.3}. Comparing the coefficients of $t^{-m_j}$ in the block joining opposite boundary layers fixes the two internal transports up to $(-1)^{m_j-1}$, since the unique shortest path is straight. This fixes the stated cycles and proves uniqueness. Specializing to scalar unit links proves the finite part of Theorem~\ref{th:7.1}. Closing large even boxes costs only a boundary term as in Corollary~\ref{th:4.1}, giving the plane inequality.\qed

At inverse temperature $\beta$ and chemical potential zero the product formula for $\cosh$ gives the same argument with integral replaced by $(2/\beta)\sum_{l\ge0}$ at $t_l=(2l+1)\pi/\beta$. The grand-potential excess is at least $(2\mathcal D/\beta)\sum_{l\ge0}b_\Omega(t_l)$.

\Needspace{8\baselineskip}
\subsection{The Dirac singularity}\label{sec:7.2}

\Needspace{4\baselineskip}
\begin{proposition}\label{th:7.3}
Write $e(b)$ for the half-filled plane energy at constant flux $\pi+b$, in radians. Then
\begin{equation}\label{eq:7.4}
e(b)-e(0)=\frac{\zeta(3/2)}{\sqrt2\,\pi^2}|b|^{3/2}
                          +o(|b|^{3/2}).
\end{equation}
No fixed local Laurent polynomial approximates $\Delta_2$ with error $O(d_2)$ even on constant fields.
\end{proposition}

\smallskip\noindent\textit{Proof.}\enspace Tan and Thouless~\cite{ref4} derived the exponent from the discrete Dirac problem. We give the heat-trace argument to fix the normalization. Take $b>0$ by conjugation. For magnetic shifts $UV=-e^{ib}VU$, write $X=U+U^*$, $Y=V+V^*$, $A=X^2+Y^2$ and $H^2=A+bM$ with $M=(XY+YX)/b$. Put $F_b(s)=\tau e^{-sA}$ and $K_b(s)=\tau e^{-sH^2}$.

The squared shifts have commutation phase $4b$. Thus $F_b(s)$ is the expected return indicator of a square walk of Poisson length with mean $4s$, weighted on return by $\cos(4b A_n)$ for signed area $A_n$. Conditional on return at even length $n$, $\mathbb E A_n^2=O(n^2)$ and the characteristic function of $A_n/n$ tends to $(x/4)/\sinh(x/4)$ at argument $x$~\cite{ref21}.

Both statements follow by rotating the walk to two independent sign bridges. The area is their bilinear form with kernel $\operatorname{sgn}(j-i)/4$ up to orientation. Removing the within-block terms of a partition into $m$ equal blocks costs $O(1/m+1/n)$ in mean square after division by $n$. For fixed $m$ the normalized block sums converge by Stirling's formula to Gaussian increments conditioned to sum to zero. On projecting off constants, the limiting kernel $\operatorname{sgn}(t-s)/4$ has paired singular values $1/(4\pi k)$, $k\ge1$, giving the stated product.

The return probability at even $n$ is $4^{-n}\binom n{n/2}^2\sim2/(\pi n)$. Poisson concentration and the limiting even probability $1/2$ give
\[
\frac{F_b(u/b)}b\longrightarrow\frac1{\pi\sinh(4u)},\qquad
 \frac{F_0(u/b)}b\longrightarrow\frac1{4\pi u}.
\]
The turns in $H^2$ contribute at this same scale. The commutation relation gives $\|M\|\le4$, $0\le16I-M^2\le C(A+bI)$ and $\|[e^{-sA},M]\|\le Cb(\sqrt s+bs)$. For the second bound expand $M=i(U-U^*)(V-V^*)+O(b)$ and use $\|\{X,V-V^*\}\|\le4b$. For the last one, commuting a squared shift through $M$ gives $\|[A,M]\psi\|\le Cb(\|A^{1/2}\psi\|+b\|\psi\|)$, which integrates to the stated bound.

In the Duhamel series at $s=u/b$, odd orders vanish under $U\mapsto-U$. Keep the longest heat factor in each trace and commute the others through $M$. At fixed order the commutator error is $o(b)$ since the reserved trace is $O_u(b)$, and $M^{2j}$ can then be replaced by $4^{2j}I$ using the second bound. The absolute order-$l$ term divided by $b$ is bounded by $C_u(l+1)(4u)^l/l!$, since $F_b(s)\le F_0(s)\le C/(1+s)$. Thus the even orders multiply the straight-walk limit by $\cosh(4u)$ and $K_b(u/b)/b\to\coth(4u)/\pi$.

The area second moment and the vanishing first Duhamel term bound $|K_b(u/b)-F_0(u/b)|/b$ by $Cu$ for $u\le1$, and monotonicity bounds it by $C$ thereafter. The heat integral for the square root gives
\[
\lim_{b\downarrow0}\frac{e(b)-e(0)}{b^{3/2}}
   =\frac1{4\pi^{3/2}}\int_0^\infty
          \left(\coth(4u)-\frac1{4u}\right)u^{-3/2}\,du
   =\frac{\zeta(3/2)}{\sqrt2\,\pi^2},
\]
where the last equality follows from the partial fractions of $\coth$. On a constant field a local Laurent polynomial is analytic in $b$. An error $O(1-\cos b)$ would force its constant and linear terms to vanish, contradicting \eqref{eq:7.4}.\qed

For a lower bound one may retain only $t\ge\sqrt5$ in \eqref{eq:7.2} for scalar unit links. The resulting spectral function is smooth, and the discarded deficit is nonnegative. The centering argument in Appendix~\ref{sec:A} then gives finite certificates for every strict submargin of $c_2$.

\section{The sharp local quotient}\label{sec:8}

The stripe in Section~\ref{sec:5} is selected by a winding current. On the plane the least expensive small perturbation per unit defect has a different symmetry. To compare amplitudes and periods define
\[
\gamma_q=\inf_{d_q>0}\frac{\Delta_q}{d_q},\qquad
 \gamma_q(\delta)=
 \inf_{\substack{d_q>0\\ \max_f\operatorname{dist}(\Phi_f,\{\pm2\pi/q\})\le\delta}}
                  \frac{\Delta_q}{d_q}.
\]
Both infima run over all periodic face fields, with arbitrary mean flux. Distances are angular. The numerator is evaluated at the fixed chemical potential of Section~\ref{sec:2}. For example, zero flux gives $\gamma_2\le(1-8/\pi^2)/2<0.096$ by $\tau|H|\le2$ and the zero-field dispersion. At one third the same trial gives $\gamma_3<0.010$.

To see the latter bound, take $t=2\cos u+2\cos v$ and $a=-\mu_3$. At zero flux, $d_3=9/2$ and $\Delta_3=\bar S-\overline{(t-a)_+}$. The even coefficients of $y$ beyond the constant are negative by Section~\ref{sec:6.1}, so truncation at degree $20$ gives $\bar S\le0.376280789$. Divide each circle into $M=128$ equal arcs centered at $2\pi j/M$. With $c_j=\cos(2\pi j/M)$ and $s=\sin(\pi/M)/(\pi/M)$, Jensen's inequality on each square gives
\[
\overline{(t-a)_+}\ge M^{-2}\sum_{j,k=0}^{M-1}
       \big(2s(c_j+c_k)-a\big)_+\ge0.331852443 .
\]
For the last bound, fold the angles into $[0,\pi]$ and treat $\pi$ exactly. At the other nodes use $\pi<22/7$ and the lower Taylor bound of degree $34$ for the cosine. The resulting rational sum is evaluated in \mbox{\small\texttt{tools/third\_flat\_test.py}}. Dividing the difference by $9/2$ proves the claim.

\Needspace{8\baselineskip}
\subsection{Checkerboards and a change in mean flux}\label{sec:8.1}

\Needspace{4\baselineskip}
\begin{theorem}\label{th:8.1}
Let $x=\sin u$, $y=\sin v$ for independent uniform angles, $D=16-4(x^2+y^2)$ and $s(D)=\sqrt{4+\sqrt D}$. Then
\begin{equation}\label{eq:8.1}
\begin{aligned}
 \chi_4&=-8\langle x^2y^2s''(D)\rangle,\\
 0.0011&\le\gamma_4<0.003609122<0.0037414437<\chi_4<0.0037414440 .
 \end{aligned}
\end{equation}
The infimum with $h_4=0$ is $\chi_4$. The quadratic quotient also has minimum $\chi_4$, uniquely at wave vector $(\pi,\pi)$ modulo $2\pi$. For $\Phi_{ij}=\pi/2+t^2/8+(-1)^{i+j}t$ and sufficiently small nonzero $t$,
\begin{equation}\label{eq:8.2}
\Delta_4-\chi_4 d_4\le-t^4/2000 .
\end{equation}
Every sequence approaching $\gamma_4$ satisfies
\begin{equation}\label{eq:8.3}
\liminf h_4/d_4>0,\qquad
       \liminf\langle\cos^4\Phi_f\rangle/d_4>0 .
\end{equation}
\end{theorem}

\smallskip\noindent\textit{Proof.}\enspace The equation $h_4=0$ gives $z_g=-\bar z_f$ on every edge. Hence the field is a pure checkerboard, a modulation of the type considered in~\cite{ref22}. Set $z=|\sin t|$ and $D_z=D-8zxy$. Equation \eqref{eq:5.1} gives
\[
\Delta_4=\tfrac14\langle s(D)-s(D_z)\rangle
       -\tfrac14\langle(\sqrt{4-\sqrt{D_z}}-a)_+\rangle,\qquad a=-\mu_4 .
\]
The last term accounts for occupation of the second negative band. Pairing $xy$ and $-xy$ in the Taylor series of $s$ leaves nonnegative terms in the first difference for $z<1$, and the estimate passes to $z=1$ by continuity. The first two are $\chi_4z^2+Cz^4$, with $C=-1024\langle x^4y^4s^{(4)}(D)\rangle/24>0.000546$. For the latter bound apply Jensen's inequality to the convex function $-s^{(4)}$. The mean of $D$ with weight $x^4y^4$ is $28/3$.

The occupation term vanishes for $z\le3/4$ and is convex where it becomes positive. It is bounded by its value at one times $(4z-3)_+\le z^4$. At one, write $|x|=\cos p$, $|y|=\cos q$ in the contributing quadrants. There $p,q<0.4$ and the positive part is at most $(1/4-0.69\sqrt{p^2+q^2})_+$. Radial integration bounds the term by $0.000440$. Thus
\begin{equation}\label{eq:8.4}
\Delta_4\ge\chi_4z^2+10^{-4}z^4,\qquad d_4=z^2 .
\end{equation}
The limit $z\to0$ proves sharpness on this family.

Allow now a mean shift $b$ in $\Phi_{ij}=\pi/2+b+(-1)^{i+j}t$. Direct averaging gives $d_4=\sin^2t+3\sin^2b-2\sin^2b\sin^2t$. Translation reverses $t$, and stationarity removes the term linear in $b$. For $b=O(t^2)$ we have
\begin{equation}\label{eq:8.5}
\Delta_q-\chi_q d_q=A_q b^2+B_qbt^2+C_qt^4+O(t^6),
\end{equation}
where the notation also covers $q=5$ upon replacing the base angle by $2\pi/5$ and taking $\chi_5$ as in Appendix~\ref{sec:C}. Appendix~\ref{sec:C} gives the quadratic minimum and coefficient bounds. In particular $A_4/64+B_4/8+C_4<-1/2000$, proving \eqref{eq:8.2}. The finite trial $\tan(b/2)=2231/100000$, $\tan(t/2)=3753/10000$ gives the upper bound in \eqref{eq:8.1} by the polynomial estimate in Appendix~\ref{sec:C}.

For \eqref{eq:8.3} fix an approximation $F$ from Theorem~\ref{th:A.2} with error $\epsilon d_4$, centered to first order at the wells and symmetrized under conjugation. If $h_4=o(d_4)$, replace each patch by the alternating extension of its central phase. The map $z\mapsto-\bar z$ is an isometry, and the squared error of one step is twice the edge penalty. Taylor expansion along paths in the patch bounds the change in the mean by $O_F(\sqrt{Gh_4}+h_4)$. The same estimate allows averaging the two choices of central parity. By \eqref{eq:8.4} the limiting lower quotient is at least $\chi_4-2\epsilon$.

If instead $\langle\cos^4\Phi_f\rangle=o(d_4)$, write $\Phi_f=\sigma_f(\pi/2+u_f)$ with $|u_f|\le\pi/2$. Patches meeting a change of sign have density $O_F(d_4)$. Since $\langle u^4\rangle=o(d_4)$, Hölder's inequality bounds the change in the mean on rounding these patches to $\sigma_f\pi/2$ by $O_F(d_4^{3/4}\langle u^4\rangle^{1/4})=o(d_4)$.

On all other patches use the common quadratic expansion, whose averaged cubic remainder is $o(d_4)$. Extending its quadratic term across the discarded patches costs $o(d_4)$ by Cauchy--Schwarz.

The rounded field costs at least $0.009970$ times its defect by Appendix~\ref{sec:C}. The quadratic term costs at least $\chi_4$ times its quadratic defect, up to the approximation error. Letting $\epsilon\downarrow0$ in either case contradicts \eqref{eq:8.1}.\qed

\Needspace{8\baselineskip}
\subsection{The fourth-order term with no bound on the period}\label{sec:8.2}

\Needspace{4\baselineskip}
\begin{theorem}\label{th:8.2}
With the coefficients in \eqref{eq:8.5}, put $Q_q=C_q-B_q^2/(4A_q)$. For all sufficiently small $\delta>0$ we have
\begin{equation}\label{eq:8.6}
\begin{aligned}
 \gamma_4(\delta)&=\chi_4+Q_4\delta^2+O(\delta^3),
                 &-0.000539&<Q_4<-0.000515,\\
 \gamma_5(\delta)&=\chi_5,
                 &0.00197288920&<Q_5<0.00197288921,
 \end{aligned}
\end{equation}
where $0.0008254864142671<\chi_5<0.0008254864142672$. At one fifth the infimum is approached by infinitesimal checkerboards.
\end{theorem}

\smallskip\noindent\textit{Proof.}\enspace First take a common orientation and write $u_f=\Phi_f-2\pi/q$ with $\|u\|_\infty\le\delta$. Put $J=\langle(u_f+u_g)^2/2\rangle_{f\sim g}$ and $U_4'=\langle u^4\rangle$. The quadratic term $\mathcal Q$ of $\Delta_q-\chi_qd_q$ satisfies $\mathcal Q\ge cJ$ by Appendix~\ref{sec:C}. Its symbol has value $A_q$ at zero momentum. With $X=(1+\cos k_x)/2$, $Y=(1+\cos k_y)/2$ there is an integer $m$ such that the averaging operator $L$ of multiplier $((X+Y)/2)^m$ satisfies
\[
\mathcal Q(u)\ge A_q\langle(Lu)^2\rangle .
\]
By evenness and twice differentiability, the symbol divided by $A_q$ is at least $1-K(1-v)$ near $v=(X+Y)/2=1$. A sufficiently high power $v^{2m}$ lies below this line there, by convexity, and below a positive multiple of $v$ on the remaining interval.

For a translation $r$ let $s_r=(-1)^{r_1+r_2}$ and $e_r=u(\cdot+r)-s_ru$. Telescoping gives $\langle e_r^2\rangle\le4|r|_1^2J$. Expanding the translated cube gives $\langle u^2e_r\rangle=(1-s_r)\langle u^3\rangle/3+O_r(\delta J)$. Hence the cubic monomial $\langle u\,u(\cdot+r)u(\cdot+p)\rangle$ equals
\[
\tfrac13(s_r+s_p+s_rs_p)\langle u^3\rangle+O_{r,p}(\delta J).
\]
The parenthesis is its $bt^2$ coefficient on a shifted checkerboard. Also $\langle u^2Lu\rangle=\langle u^3\rangle/3+O(\delta J)$ because the multiplier of $L$ is one at zero and zero at the corner. In the quartic terms replace each translate by its signed value at the origin. Cauchy--Schwarz bounds each resulting error by $O_r(\delta\sqrt{J U_4'})$. The summable range estimates in Appendix~\ref{sec:C} therefore give
\[
\Delta_q-\chi_qd_q=\mathcal Q(u)+B_q\langle u^2Lu\rangle+C_qU_4'
                              +O(\delta(J+U_4')) .
\]
Use an $O(\delta)$ fraction of $\mathcal Q$ to absorb the $J$ error and complete the square in $Lu$. The lower bound is $(Q_q-O(\delta))U_4'$. At one fifth this is positive for small $\delta$. At one quarter use $U_4'/d_4\le\delta^2(1+O(\delta^2))$ and take $b=-B_4t^2/(2A_4)$ with $t+b=\delta$ for the matching upper bound.

Finally allow independent orientations, $\Phi_f=\sigma_f(2\pi/q+u_f)$. Let $w$ be the defect of the rounded sign field. By Appendix~\ref{sec:C}, $\Delta_q(\sigma,0)\ge(\chi_q+2c)w$ for some $c>0$. Smooth from below as in Section~\ref{sec:4.1}, choosing the smoothing radius so that the loss at the rounded field is at most $cw$ by Lemma~\ref{th:2.1}. The smooth trace agrees with the original trace for small perturbations of a common sign.

In a Chebyshev term of order $n$, the increment from $0$ to $u$ is the same as for a common sign except on patches meeting a sign change, of density $O((n+1)^2w)$. The angular derivative bounds of Appendix~\ref{sec:A} and rapid coefficient decay make the total discrepancy $O(\delta w)$. Writing $d_q^+(u)$ for the common-sign defect, we obtain
\[
\begin{aligned}
 \Delta_q(\sigma,u)&\ge\Delta_q(+,u)+(\chi_q+c)w-O(\delta w),\\
 d_q(\sigma,u)&=d_q^+(u)+w+O(\delta w).
 \end{aligned}
\]
The common-sign infimum is at most $\chi_q$ by the infinitesimal checkerboard trial. For small $\delta$ the margin $cw$ absorbs both errors, so allowing sign changes leaves this infimum unchanged.\qed

\section*{Declarations}\phantomsection\addcontentsline{toc}{section}{Declarations}

\noindent \textbf{Proof data.} The ancillary directory \mbox{\small\texttt{anc/}} contains the verification programs and six certificates. The file \mbox{\small\texttt{README.txt}} lists the inputs for each calculation, including the Gram matrices in Appendix~\ref{sec:B} and the sign-field data in Appendix~\ref{sec:C}. With Python 3.10 or later, run \mbox{\small\texttt{python -B -S tools/replay.py}} and \mbox{\small\texttt{python -B -S tools/verify\_signed\_grand.py}} from \mbox{\small\texttt{anc/}}. Both commands use only the standard library.

\noindent \textbf{Earlier version.} An earlier account of the quarter-, third- and half-filling results appeared in~\cite{ref23}.

\noindent \textbf{Use of artificial intelligence.} The author used GPT-6.2 Astra in preparing and reviewing the manuscript and the accompanying code. The author takes responsibility for the accuracy and integrity of the work.

\appendix
\section{Finite sums of squares for relative bounds}\label{sec:A}

Section~\ref{sec:3} gives a particular lower bound. Conversely, given a strict lower bound on a spatial mean relative to a local defect, can one certify it on a finite patch?

\subsection{Reflection of a block}\label{sec:A.1}

Consider periodic circle variables on $\mathbb Z^d$. For a finite nonempty set $S\subset\{z:|z|=1\}$ of reference values put $P(z)=\prod_{s\in S}(z-s)$ and
\[
D=|P(z_0)|^2+\tfrac12\sum_{|e|_1=1}|z_e-z_0|^2 .
\]
Let $d_0$ be a real local Laurent polynomial invariant under coordinate reflections and zero at the constant references. Assume $c\langle D\rangle\le\langle d_0\rangle\le C\langle D\rangle$ with $0<c\le C$.

\Needspace{4\baselineskip}
\begin{theorem}\label{th:A.1}
Suppose $f$ is a real local Laurent polynomial with the same symmetries, vanishing at every constant reference. If $\gamma=\inf_{\langle d_0\rangle>0}\langle f\rangle/\langle d_0\rangle>-\infty$, then for every $b<\gamma$ there are finitely many local Laurent polynomials $v_j$ such that for every period
\begin{equation}\label{eq:A.1}
\langle f-bd_0\rangle=\sum_j\langle|v_j|^2\rangle .
\end{equation}
For $f,d_0,P$ over $\mathbb Q(i)$ and rational $b$, the Gram matrix may be taken over $\mathbb Q(i)$.
\end{theorem}

\smallskip\noindent\textit{Proof.}\enspace Since $f-bd_0$ has mean at least $c(\gamma-b)\langle D\rangle$, it suffices to use $D$ as defect and zero as target. In the case $d_0=D$, the derivative of $f$ along constant configurations vanishes at each well since $D$ vanishes quadratically. Let $a_j(s)$ be the partial angular derivative in site $j$ there. Interpolate polynomials of degree less than $|S|$ by
\[
isP'(s)r_j(s)=a_j(s),\qquad s\in S .
\]
Then $\sum_jr_j=0$. Subtracting $\sum_j\Re[P(z_j)r_j(z_j)]$ leaves the mean unchanged, respects reflections and makes every first derivative vanish at every well.

Fix $b<t<\gamma$ and let $F=f-tD$ after this correction. Take $Q=[-R,R]^d$ containing the support, $R\ge1$. Reflect a block of side $M>2R$ periodically along each axis in the order $0,\ldots,M-1,M-1,\ldots,0$. Its mean $B_M$ of $F$ is at least $(\gamma-t)$ times the reflected mean of $D$. It therefore has only the constant wells as zeros, with positive definite angular Hessians there.

Averaging over translates gives $\langle B_M\rangle=\langle F\rangle+\langle C_M\rangle$. Move each center back to its original site and fold the offsets with it. They stay in $Q$. Reflection symmetry cancels the difference except at a fraction at most $2dR/M$ of the centers. The remaining terms belong to a fixed finite list of polynomials vanishing through first order at the wells. Let $D_Q$ be the average onsite penalty in $Q$ plus the sum, over positive axes, of the mean squared chord on internal edges in that direction. Then $\langle D_Q\rangle=\langle D\rangle$. Taylor's theorem at the wells and compactness elsewhere give $|C_M|\le K D_Q/M$. For large $M$,
\[
A_M=(t-b)D_Q-C_M\ge\tfrac12(t-b)D_Q,\qquad
          \langle f-bD\rangle=\langle B_M\rangle+\langle A_M\rangle .
\]
It remains to factor two nonnegative polynomials with isolated nondegenerate zeros.

\subsection{Factorization at the wells}\label{sec:A.2}

Call either polynomial $h$, enumerate its variables and put $v=(P(z_1),z_2-z_1,\ldots,z_N-z_1)^T$. These entries generate the ideal of the constant wells, by setting all $z_j=z_1$ and dividing by $P$. The maximal ideals of distinct wells are comaximal. Vanishing of $h$ and its first derivatives puts $h$ in the intersection of their squares, hence in the square of the generated ideal. Thus $h=v^TCv$ for a Laurent matrix $C$.

On the torus $\bar v=Uv$ with diagonal unitary entries $\overline{P(0)}z_1^{-|S|}$ and $-1/(z_jz_1)$ for $j\ge2$. Hermitian symmetrization of $U^*C$ gives $h=v^*Bv$. Replacing $B$ by $(B+U^*\bar B U)/2$ preserves the identity. At a well the invertible angular Jacobian $J$ of $v$ satisfies $\bar J=UJ$. Thus $J^*BJ$ is real symmetric and equals half the Hessian of $h$. In particular $B$ is positive definite near the wells.

On the complement of these neighborhoods, $\|v\|$ and $h/\|v\|^2$ are bounded below by positive constants. Adding $L(\|v\|^2I-vv^*)$ to $B$ leaves $h$ unchanged and makes $B$ positive definite everywhere for a sufficiently large integer $L$, by the Schur complement in the direction of $v$.

Write $B=\sum_k B_k z^k$. On $\mathcal J=\{0,\ldots,m-1\}^N$ let $n_k$ count pairs with $\beta-\alpha=k$. For $m$ larger than all coordinate frequencies the block matrix
\[
G_{\alpha\beta}=B_{\beta-\alpha}/n_{\beta-\alpha}
\]
represents $h$ in the list $z^\alpha v$. Its rescaled symbol $\sum_k(|\mathcal J|/n_k)B_k z^k$ converges uniformly to $B$. Integrating its quadratic form on $\sum_\alpha z^{-\alpha}u_\alpha$ gives $|\mathcal J|u^*Gu$ with normalized Haar measure. Thus $G$ is positive definite for large $m$.

For rational data choose rational $t$. Interpolation amounts to inversion of $izP'(z)$ modulo $P$. The coefficient equations for $C$ have a solution over $\mathbb Q(i)$ on the finite support of any complex solution. All subsequent operations preserve this field. Applying the factorization to $B_M$ and $A_M$ proves \eqref{eq:A.1}.\qed

\Needspace{8\baselineskip}
\subsection{Spectral functions with a corner}\label{sec:A.3}

\Needspace{4\baselineskip}
\begin{theorem}\label{th:A.2}
To each periodic configuration associate a probability measure $\nu_z$ on $[-L,L]$. Suppose its Chebyshev moments $\int \mathrm{Ch}_n(x/L)\,d\nu_z=\langle p_n\rangle$ have real reflection-invariant Laurent representatives of range and angular $C^2$ bounds growing at most polynomially in $n$. Assume that the references have identical moments and that $\nu_z(I)\le A\langle D\rangle$ for a fixed neighborhood $I$ of $\mu$. Write $\Delta=\int f_\mu\,d(\nu_z-\nu_U)$ for a constant reference $U$ and assume $\gamma=\inf_{\langle d_0\rangle>0}\Delta/\langle d_0\rangle>-\infty$. For every $\epsilon>0$ there is a local reflection-invariant Laurent polynomial $F_\epsilon$ vanishing through first order at the wells with
\begin{equation}\label{eq:A.2}
|\Delta-\langle F_\epsilon\rangle|\le\epsilon\langle d_0\rangle .
\end{equation}
For $b<\gamma$ and $2\epsilon<\gamma-b$, the mean of $F_\epsilon-(b+\epsilon)d_0$ has a finite representation by squares.
\end{theorem}

\smallskip\noindent\textit{Proof.}\enspace Smooth $f_\mu$ as in Section~\ref{sec:4.1} at radius $\eta$ inside $I$. The error is at most $A\eta\langle D\rangle$. Write the smooth function as a Chebyshev series with rapidly decreasing coefficients $a_n$. On constant fields its mean is stationary at the wells by the finite lower ratio and the quadratic smoothing error. Subtract from $p_n$ its reference value and the partial derivative corrections of Section~\ref{sec:A.1}, calling the result $Q_n$. Linearity of interpolation and stationarity imply that the weighted corrections sum to zero in spatial mean. The smoothed excess is therefore $\sum_n a_n\langle Q_n\rangle$.

Choose the closest well $s$ to the central variable, so $|z_0-s|\le K|P(z_0)|$. For a site at distance at most $dR_n$ in a patch of radius $R_n$, telescoping bounds its root mean squared angle from this same well by $(\pi/2)(K+dR_n)\sqrt{\langle D\rangle}$. If the patch has $m_n$ sites and the second partials of $Q_n$ are bounded by $B_n$, Taylor's inequality gives
\[
\langle|Q_n|\rangle\le
       \tfrac12 B_n m_n^2(\pi/2)^2(K+dR_n)^2\langle D\rangle .
\]
The prefactor grows at most polynomially. Choose $\eta$ small and then truncate the centered series to get \eqref{eq:A.2}. Theorem~\ref{th:A.1} applies because the remaining margin is at least $\gamma-b-2\epsilon>0$.\qed

For the magnetic problem average the diagonal of $\mathrm{Ch}_n(H/4)$ over the four vertices of a central face. Reflection followed by conjugation gives the required symmetry. The range is at most $n+1$, the supremum norm at most one and the winding degree in each face at most $(n+1)^2$. The trigonometric Bernstein inequality gives polynomial derivative bounds. Comparability of the defects follows from the patch argument of Lemma~\ref{th:2.1}, and \eqref{eq:2.5} supplies the mass assumption for $q=3,4,5$. At half filling the smooth high-frequency function of Section~\ref{sec:7} needs no smoothing step.

\section{The one-fifth certificate}\label{sec:B}

For the proof of \eqref{eq:6.1} put $\theta=2\pi/5$, $\lambda=2\cos\theta=(\sqrt5-1)/2$, $P=P_5$, $T=T_5$ and $R=R_5$. Use $I_t$ from \eqref{eq:6.3} with $a=-\mu_5$.

\subsection{Projected powers and the stationary slope}\label{sec:B.1}

Write $C_j(t)=[x^j]I_t(x)$, $S(t)=(y(t)-a)/5$ and $\mathcal C=\mathbb E I_t(x)$. A bar has the meaning of Section~\ref{sec:6.1}. For $A=15-5\lambda$ the mean powers of the five roots through degree nine, starting at zero, are
\[
\begin{gathered}
 1,\ 0,\ 4,\ 0,\ \rho_4,\ t,\ \rho_6,\ 14t,\ \rho_8,\ \rho_9t ,
 \\
 \begin{aligned}
 \rho_4&=28+4\lambda,\qquad \rho_6=10\rho_4-4A,\\
 \rho_8&=10\rho_6-A\rho_4,\qquad \rho_9=153+9\lambda .
 \end{aligned}
 \end{gathered}
\]
For $j=4,6,8$ let $D_j$ be the diagonal of $H^j$ minus $\rho_j$, with mean $m_j$. For $j=7,9$ divide the axial entry of $H^j$ at distance five by the straight transport and subtract $14,\rho_9$, respectively. Call the result $B_j$ and its real mean over sites and directions $b_j$. Only these displacements survive against functions of $T$. Setting the closing phases of the coarse walks to one gives
\begin{equation}\label{eq:B.1}
\mathcal C_0=\bar S+\bar C_4m_4+\bar C_6m_6+\bar C_8m_8+
                      \overline{tC_7}\,b_7+\overline{tC_9}\,b_9 .
\end{equation}
The exact equation for $a$ is $\partial_\phi\mathcal C_0|_{\phi=\theta}=0$ on the field of constant angle $\phi$. This is an affine equation. To relate it to the spectral slope, observe that $\tau R^2=O((\phi-\theta)^2)$ by the vanishing of the reference columns. The ratio $|g(x)-I_t(x)|/(P(x)-t)^2$ is bounded by double contact and separation of the roots from $a$. The estimate in Section~\ref{sec:B.3} likewise gives $\mathcal C-\mathcal C_0=O((\phi-\theta)^2)$. Thus the equation is precisely stationarity of $\Omega_{-a}$. Equivalently $a=B'(\theta)/N'(\theta)$ for the first moment $B$ and mass $N$ of the isolated top band continued under a uniform change of flux.

For the coefficient calculation expand $y(t)$ at zero, starting at $r_0=\sqrt{5+\sqrt{10+5\lambda}}$. The coefficient at order $n\ge1$ is $-[t^n]P(y_{<n})/P'(r_0)$, where $y_{<n}$ denotes the preceding polynomial. Substitute into \eqref{eq:6.3}, with even moments of $t$ equal to $\binom n{n/2}^2$ and odd moments zero. Uniform differentiation of a path of total face exponent $m$ replaces $\cos(m\phi)$ by $-m\sin(m\theta)$. The affine slope takes opposite signs at the two endpoints for $a=-\mu_5$ in Theorem~\ref{th:6.1}, giving a unique root. For a tail estimate, $|P(v)|>28$ on $|v-r_0|=1/2$ by factorization at the five zeros. For $j=6,8,7,9$ in that order,
\[
\begin{aligned}
 {}[t^n]C_j&=(n+1)\operatorname{Res}_{v=r_0}
       \frac{(v-a)F_j(v)}{P(v)^{n+2}},\\
 (F_6,F_8,F_7,F_9)&=(v^3-20v,v,v^2-20,1).
 \end{aligned}
\]
For $C_4$ take the coefficient of $t^n$ in the residue of
$(v-a)(v^5-20v^3+(100+2A)v-2t)/(P(v)-t)^2$ at the moving root $y(t)$, or expand on the fixed circle before taking residues. The resulting coefficient bounds are $100(n+1)/28^{n+2}$ for the four functions and $2500(n+1)/28^{n+2}$ for $C_4$. For $S$ use $1/(10n\,28^n)$ at positive orders. Truncating at order $60$, the slope divided by $\sin\theta$ lies in $(1.04,1.05)\cdot10^{-19}$ at $a=2.063411937079554532$ and in $(-6.29,-6.28)\cdot10^{-20}$ at $a=2.063411937079554533$.

\subsection{Scalar comparison and short paths}\label{sec:B.2}

For \eqref{eq:6.4} take $0\le x\le4$ by symmetry. Let $z=y(-t)$, denote the two pairs of interpolation coefficients by $(c,b)$ and $(e,l)$, and put $h=x-y$, $k=x+z$, $D=2\cdot10^{-6}p_5(x/4,t/4)$. The other four roots lie below $2<a$ and $2.9<y,z<3$. For $x\le a$, clearing the contacts leaves the polynomial
\[
D h^2 k^2+(c+bh)k^2+(e-lk)h^2 .
\]
For $x\ge a$ set $Q(h)=(P(y+h)-P(y))/h$ and $W(h)=(Q(h)^2(c+bh)-(y-a)-h)/h^2$. The numerator has a double zero. The polynomial to test is
\[
k^2(DQ(h)^2+W(h))+(e-lk)Q(h)^2 .
\]
Bisect the $t$ interval, enclosing $y,z$ by monotonicity at the endpoints. On each interval use the ray $x=a_{\rm hi}w$ for the first test and $h=(4-y_{\rm lo})w$, $h=(a_{\rm lo}-y_{\rm hi})w$ for the second, $0\le w\le1$. For power coefficients $f_j$ the degree-$N$ Bernstein coefficients are $\sum_{j\le i}f_j\binom ij/\binom Nj$. Outward interval bounds and midpoint subdivision certify nonnegativity on $19035$ intervals in $t$, of maximum bisection depth $18$.

Denote by $X$ the mean squared mass of a column of $R$ at Manhattan distance five. The straight entries cancel. Two off-diagonally connected entries in $\tau T^2R^2$ must lie on this shell, with difference $(\pm5,\pm5)$. Each entry has at most one partner and there are two paths between them. Thus $\tau T^2R^2\le4\tau R^2+2X$. In \eqref{eq:6.5} replace this trace by its upper bound, obtaining $\mathcal R^+$. The coefficient of this term is positive. We have proved
\begin{equation}\label{eq:B.2}
10^6\Delta_5\ge10^6(\bar S-\mathcal C)-\mathcal R^+ .
\end{equation}

\subsection{Retaining the local cost of long returns}\label{sec:B.3}

Set $Y=\langle|1-z_1z_2z_3z_4z_5|^2\rangle$ on straight strips and use $\|Q\|_2^2=\langle|Q|^2\rangle_{\rm sym}$. For the axial entry of $H^9-15H^7$, rotate the displacement to the east, divide by the straight transport and group the paths by their first step. From these four uncentered sums subtract the reference values $-63+6\lambda,2+\lambda,2+\lambda,2+\lambda$ in the order east, west, north, south, giving amplitudes $G_E,G_W,G_N,G_S$. Their sum is $B_9-15B_7$. Removing the common first step leaves paths of length at most eight. The two transverse squared means coincide.

Use the following ordered list and weights, with the transverse multiplicity included in the last weight,
\[
\begin{aligned}
 \mathbf Q&=(D_8-15D_6+71D_4,\ D_6-5D_4,\ D_4,\ B_7,\ G_E,\ G_W,\ G_N),\\
 \mathbf k&=(0.003685,0.000087,0.000146,0.00328,0.044327,0.044327,0.088654),\\
 \mathbf r&=(75,10,1,3,21,3,9).
 \end{aligned}
\]
The estimate is
\begin{equation}\label{eq:B.3}
10^6|\mathcal C-\mathcal C_0|\le\mathcal L
   =\frac{25}2\left(0.051434+\sum_i k_ir_i\right)Y
                          +\sum_i\frac{k_i}{2r_i}\|Q_i\|_2^2 .
\end{equation}
In fact the closing phase $Z$ satisfies $\|Z-1\|_2\le5A_w\sqrt Y$ by the strip argument in Section~\ref{sec:3.2}. Apply $2ab\le r_i a^2+b^2/r_i$ to each correlation with a local amplitude. For even $n\ge4$ define
\[
(s,f,x,y,z,w)=10^6\big([t^n](S,C_4,C_6,C_8),[t^{n-1}](C_7,C_9)\big).
\]
The bound $0.051434$ is for $\sum_n A_{n,2}|s|$. The first five weights bound the sums with factors $A_{n,1}$ of the absolute values of $y,x+15y,f+5x+4y,z+15w,w$, respectively. The last of these applies to each first-step class. For $n=4,6,8,10$ the area pairs $(A_{n,1},A_{n,2})$ are $(8,8),(192,240),(3728,5856),(67200,129120)$. At larger lengths use $A_w\le\lfloor n^2/16\rfloor$. The coefficients through order $30$ come from Section~\ref{sec:B.1}. From $32$ on, each weighted summand is bounded by $5\cdot10^9(n+1)^5 7^{-n}$, with tail below $10^{-8}$. This proves \eqref{eq:B.3}.

\subsection{Centering and verification of the Gram identity}\label{sec:B.4}

For an exponent vector $k$ put $m=\sum_fk_f$. In the short-path differences in \eqref{eq:B.1} replace each cosine minus its reference value by
\begin{equation}\label{eq:B.4}
\cos\!\left(\sum_fk_f\Phi_f\right)-\cos(m\theta)
      -\frac{\sin(m\theta)}{\sin\theta}\sum_fk_f(\cos\Phi_f-\cos\theta).
\end{equation}
The sum of the subtractions vanishes in the mean by the slope equation. Each resulting polynomial vanishes through first order at both wells. The centered fourth moment is identically zero. Denote the centered means of $m_6,m_8,b_7,b_9$ by the entries of $\mathbf V$. Then $10^6(\mathcal C_0-\bar S)=g\cdot\mathbf V$, where each entry of $g=10^6(\bar C_6,\bar C_8,\overline{tC_7},\overline{tC_9})$ differs by less than $10^{-11}$ from the corresponding entry of
\[
\begin{aligned}
 (\widehat g_6,\widehat g_8)&=(3155.55224600543,-191.87000441659),\\
 (\widehat g_7,\widehat g_9)&=(-227.19329054549,14.98262658424).
 \end{aligned}
\]
For a mask of radius $r$ in Manhattan distance and $l=\sum|k_f|$, the absolute mean of \eqref{eq:B.4} is at most $2(2+r)^2(l^2+2l)d_5$. To see this, choose the nearest well to $z_0$, at chord distance at most $2|z_0^2-\lambda z_0+1|$, then telescope to each face and apply the second-order Taylor bound. Summation with the path multiplicities gives $|(g-\widehat g)\cdot\mathbf V|\le0.001d_5$.

The final identity is
\begin{equation}\label{eq:B.5}
-\widehat g\cdot\mathbf V-\mathcal R^+-\mathcal L-10d_5
                =\sum_{\nu=1}^{14}\langle v_\nu^*G_\nu v_\nu\rangle_{\rm sym}.
\end{equation}
Use the eight-step characters of Section~\ref{sec:3.3}. For $s=e^{i\theta}$ write $s^m=a_m+b_ms$ with $(a_m,b_m)$ in order modulo five equal to
\[
(1,0),\ (0,1),\ (-1,\lambda),\ (-\lambda,-\lambda),\ (\lambda,-1).
\]
Choose the first representatives $p,q$ of residues zero and one. The entries of $v_\nu$ are $z^k-a_mz^p-b_mz^q$ for all other characters. The real matrices have entries in $\mathbb Q(\lambda)$, with $\lambda^2=1-\lambda$.

The file \mbox{\small\texttt{verification/fifth-gram.json}} gives all fourteen Gram matrices with common denominator $25200000000000$. Expanding the quadratic forms over $\mathbb Q(\lambda)$ gives zero residual in all $2629$ classes, including the constant.

For positivity multiply the numerator matrices by $10^{25}$, replace $10^{25}\lambda$ by its integer floor and subtract from each diagonal the sum of absolute values of the original $\lambda$ coefficients in that row. This gives a lower matrix in quadratic-form order. The integer Schur test of Section~\ref{sec:3.3} has only positive pivots in all fourteen blocks. Combining \eqref{eq:B.2}, \eqref{eq:B.3}, \eqref{eq:B.5} and the rounding bound yields $10^6\Delta_5\ge(10-0.001)d_5$, as claimed.\qed

\section{Estimates for the nonlinear comparison}\label{sec:C}

\subsection{The quadratic forms}\label{sec:C.1}

Normalize Fourier coefficients by $\sum_k|\widehat u(k)|^2=\langle u^2\rangle$. Write $\mathcal H_q$ for the symbol of the grand-potential Hessian and $D_q$ for the symbol of the quadratic term of $d_q$. With $X,Y$ as in Section~\ref{sec:8.2} and $\theta=2\pi/5$,
\[
D_4=1+X+Y,\qquad D_5=8+4\sin^2\theta-4(X+Y),\qquad
 \chi_q=\frac{\mathcal H_q(\pi,\pi)}{2D_q(\pi,\pi)} .
\]
The estimates needed in Section~\ref{sec:8} are
\begin{equation}\label{eq:C.1}
\mathcal H_q(k)-2\chi_qD_q(k)\ge
 \begin{cases}
  0.023(X+Y),&q=4,\\
  0.000536(X+Y),&q=5 .
 \end{cases}
\end{equation}
Subtracting the exact corner value before estimating the tail preserves the zero at $(\pi,\pi)$.

A vertical bond wave gives a flux wave with squared amplitude $2-2\cos k_x$. If $K_{x,y}$ is the kernel of the vertical bond Hessian, the flux coefficients are
\[
H_{j,y}=-\sum_{x>j}(x-j)K_{x,y},\qquad
        H_{-j,y}=H_{j,y}=H_{j,-y}\quad(j\ge0).
\]
This is the decaying inverse of the second difference. It avoids the same-bond contact term. The identification extends to the axes by continuity, which follows from the local expansions below.

At quarter filling differentiate the odd part of the occupied projection,
\[
-\tfrac14\big[H F(W)+(H^3-4H)F(W)(12+W)^{-1/2}\big],\qquad
 F(W)=(4+\sqrt{12+W})^{-1/2},
\]
where $W=P_4(H)$. Write $f_n,g_n$ for the coefficients of $F(w)$ and $F(w)/\sqrt{12+w}$ at zero. Both functions have modulus at most $1/2$ on $|w|=10$. For a vertical bond wave of unit amplitude, $\|H'\|,\|H''\|\le2$ and $\|W'\|\le640$. Thus $A_n=f_nH+g_n(H^3-4H)$ satisfies $10^n\|A_n\|\le42$ and $10^n\|A_n'\|\le53$. Differentiating the trace against $H'$ and adding the sine and cosine contributions bounds the order-$n$ bond symbol by $(100+6720n)(2/5)^n$.

Each term comes from a polynomial primitive of degree $m=4n+4$. The bond symbol is even in each coordinate by reflection and conjugation, and vanishes at $k_x=0$ by gauge invariance. Markov's inequality in $\cos k_x$ bounds the cost of division by $2-2\cos k_x$ by $m^2/2$. For the resulting flux polynomial $P(X,Y)$ a second application gives
\[
|P(X,Y)-P(0,0)(1+X+Y)|\le(1+2m^2)\|P\|_\infty(X+Y).
\]
The rational calculation in \mbox{\small\texttt{tools/verify\_sharp\_response.py}} retains orders through $51$ and frequencies at most $12$ in each variable. At Bernstein bidegree $(16,16)$ the smallest noncorner coefficient ratio of the subtracted polynomial to $X+Y$ exceeds $0.02305672$. For each discarded mode use the preceding bound with $m$ the larger frequency. For rounding and the tail use the common majorant
\[
B_n=\tfrac54m^2(100+6720n)(1+2m^2),\qquad m=4n+4.
\]
Rounding $f_n,g_n$ to within $2/2^{215}$ and truncating the series give respective costs relative to $X+Y$ bounded by $\sum_{n=0}^{51}B_n4^n\cdot4/2^{215}$ and $2B_{52}(2/5)^{52}$, since the tail ratio is below $1/2$. The three errors together cost at most $(9281+1+7161)10^{-9}$, leaving the first bound in \eqref{eq:C.1}.

At one fifth let $r_0$ be as in Appendix~\ref{sec:B}, $\Gamma=\{|z+r_0|=1/2\}$ oriented positively, and $P=P_5$. Use
\begin{equation}\label{eq:C.2}
G(z)=(z-H)^{-1}
   =\sum_{n\ge0}\frac{B(z,H)P(H)^n}{P(z)^{n+1}},\qquad
 B(z,x)=\frac{P(z)-P(x)}{z-x}.
\end{equation}
At the reference $P(H)=T_5$ and $|P(z)|>28$ on $\Gamma$. For $v=(x,y)$ with $x>0$, let $J_v$ be the derivative of $H$ in the positive vertical bond based at $v$. Then
\[
K_{x,y}=\frac1{2\pi i}\oint_\Gamma\operatorname{Tr}(J_0G(z)J_vG(z))\,dz .
\]
Expand both resolvents through total order $35$. For terms with $H^iT_5^l,H^jT_5^m$, $n=l+m$, the scalar multiplier is the coefficient of $w^{n+1}$ in
\[
B_i(w-r_0)B_j(w-r_0)\,[P(w-r_0)/w]^{-n-2},\qquad B_i(z)=[x^i]B(z,x).
\]
The straight-walk counts at displacement $5(a,b)$ are $\binom l{(l+a+b)/2}\binom l{(l+a-b)/2}$ with inadmissible binomials set to zero. At order $n$ the kernel is bounded by $18(n+1)7^{-n}$ and supported on $x+|y|\le M=(5n+8)/2$, since the order-$l$ resolvent has norm at most $3\cdot7^{-l}$. Summing the inverse differences bounds the Fourier weight by $36M^4(n+1)7^{-n}$. Corner subtraction costs at most another factor $2M^2(X+Y)$.

Keep frequencies through $27$ in each direction and enclose the residues on the grid $10^{-90}\mathbb Z$. The total omitted weight and rounding cost are below $2\cdot10^{-18}$, and the corner-subtracted error below $4\cdot10^{-15}(X+Y)$. For both tests the Bernstein coefficient of $\mathrm{Ch}_j(2X-1)$ at index $a$ in degree $N$ is
\[
\binom Na^{-1}\sum_l(-1)^{j-l}\binom{2j}{2l}\binom{N-j}{a-l}.
\]
At $N=36$ subtract the corner coefficient of the fifth-flux polynomial and divide each remaining coefficient by $(a+b)/36$, the corresponding coefficient of $X+Y$. Adding $8\chi_5$ and subtracting the error bound gives \eqref{eq:C.1}, with $0.01918105843641303<\mathcal H_5(\pi,\pi)<0.01918105843641305$.

\subsection{Higher derivatives and a finite trial}\label{sec:C.2}

The series \eqref{eq:4.6} and \eqref{eq:C.2} give expansions uniform in the period. In a patch of radius $m$ the axial gauge turns a flux change of size $\delta$ into bond changes of size at most $m\delta$. To control the real background, use the fixed radius $q$ in each row of $P_q(H)$, so $\|P_q(H)\|\le4+O(\delta)$ by the finite path expansion. For the derivative of an order-$n$ term, use its full patch of radius $m=qn+q$ and a complex disk of radius $c/m$ in the flux parameter. The change of the local bonds stays uniformly small. Cauchy's estimate thus costs only a polynomial in $n$ times a geometrically decreasing bound at any fixed derivative order. The same argument bounds the fifth-order Taylor remainder after averaging by $C\delta\langle u^4\rangle$, using the sum of fourth powers in each patch to bound its maximum. This justifies the range summations in Section~\ref{sec:8.2}.

For \eqref{eq:8.5} use upward angles $x(2\pi/q+b)+(x\bmod2)(-1)^yt$ and horizontal links one. A closed walk carries the factor $\exp(2\pi i m/q+i m b+i l t)$ for ordinary and staggered winding sums $m,l$. Extract the coefficients of $b^2,bt^2,t^4$ by differentiation and subtract the corresponding defect terms. For $q=4$ keep \eqref{eq:4.6} through order $63$ for the mixed derivative. For $q=5$ keep \eqref{eq:C.2} through order $40$ with weight $z-\mu_5$. With complex radii $1/(8192(5n+4))$ and $1/8192$ for $b,t$, respectively, the omitted fifth-flux mixed and quartic coefficients cost less than $2\cdot10^{-13}$ each. The enclosures are
\[
\begin{aligned}
 0.060775&<A_4<0.061776,\\
 -0.01661&<B_4<-0.01658,\\
 0.000596&<C_4<0.000597,\\
 0.0826042685803&<A_5<0.0826042685804,\\
 -0.0170772991064&<B_5<-0.0170772991059,\\
 0.0028555135254&<C_5<0.0028555135259 .
 \end{aligned}
\]
For the finite trial in \eqref{eq:8.1} write $a=-\mu_4$, $z=(E-a)/6$, $r=7/8$, $N=184$, $2rw=1+r^2-(1+r)^2z^2$ and $\epsilon=(1+r)r^{N+1}/(1-r)$. The Legendre generating function gives
\[
Q(z)=\frac{(1+r)z}{1+\epsilon}\sum_{j=0}^{N}r^j P_j^{\rm Leg}(w),
 \qquad (E-a)_+\ge\tfrac12(E-a)(1+Q(z)).
\]
The bound $|Q|\le1$ follows from the geometric tail for $|z|\ge1/15$ and positivity of the series at $w>1$ for smaller nonzero $|z|$. The walk calculation in \mbox{\small\texttt{tools/verify\_detuned.py}} uses $\tau \mathrm{Ch}_{2j}(H/4)=2\|\mathrm{Ch}_j(H/4)\delta_0\|^2-1$ with dyadic arithmetic and explicit error bounds. The two types of site give the same diagonal by rotation. With $1.755879890978<a<1.755879890979$, the ratio is at most $0.00360912185$.

\subsection{Exact sign fields}\label{sec:C.3}

At $q=4$ write $z_f=i\sigma_f$ with $\sigma_f=\pm1$. Then $G=t_I=0$ and $h_4=1-\langle\sigma_f\sigma_g\rangle_{f\sim g}$. Only straight four-step paths reach the support of $T_4$. Expanding $R_4^2$ and weighting each closed walk by $\Re\prod_f(i\sigma_f)^{w_f}$ for its winding numbers $w_f$ gives
\[
\begin{aligned}
 \tau R_4^2
 &=\tau(H^8-16H^6+72H^4-64H^2+12I)\\
 &=144-160\langle\sigma_f\sigma_g\rangle_{f\sim g}
      +16\left\langle\prod_{f\in B}\sigma_f\right\rangle
 \le160h_4 ,
 \end{aligned}
\]
where the last mean runs over $2\times2$ blocks $B$ of faces. The routine \mbox{\small\texttt{check\_residual()}} in \mbox{\small\texttt{tools/verify\_signed\_grand.py}} enumerates the walks and gives the three coefficients above.

In \eqref{eq:3.2} take $p(u,v)=p_0(v)=48.75-34v+18v^2-6v^3+10.5v^4$. The two Bernstein tests of Section~\ref{sec:3.1} hold at both endpoints of the interval for $a$ (the zero-slope case in \mbox{\small\texttt{tools/verify\_ten\_step.py}}). By \eqref{eq:3.1} the residual cost in millionths is at most $\tau(R_4p_0(T_4/4)R_4)$. Each column of $R_4$ is supported within $[-3,3]^2$ of its base. In each residue class modulo four, preserved by $T_4$, this support lies among the corners of one coarse square. Bounding every phase by one in modulus gives entry bounds $7005/128$, $299/32$ and $207/64$ for equal, adjacent and opposite corners. The absolute row sum on these corners is at most $9811/128<77$. Hence \eqref{eq:3.5} gives
\[
10^6\Delta_4\ge(18450+3840-77\cdot160)h_4=9970h_4 .
\]
For $q=5$ take $\Phi_f=\sigma_f\theta$ with $\sigma_f=\pm1$. Let $p$ be the fraction of unlike edges, so $d_5=2(3+\lambda)p$. In \eqref{eq:6.4} the alternative multiplier $33.5-1.2x^2+0.45t^2$ in the unscaled spectral variables is verified by the two polynomial tests of Section~\ref{sec:B.2}. With $M=\tau R^2$, $J=\tau H^2R^2$ and $X$ as in Section~\ref{sec:B.2}, the residual cost is at most $35.3M-1.2J+0.9X$ in millionths.

A coarse square has phase one if all its rows are constant in sign, and likewise for its columns. The better of the two union bounds on internal edges gives probability at most $20p$ for a nontrivial phase. Thus $\langle|Z-1|\rangle\le40p\lfloor n^2/16\rfloor$ for a return of length $n$. With the coefficient notation of Section~\ref{sec:B.3}, sum this bound times $|s|$ plus the sums of absolute Laurent coefficients of $xD_6+yD_8$ and $zB_7+wB_9$, counted over returns. Here $D_4=0$ and only eight returns at length four contribute. The series through length $30$ and the tail bounds of Section~\ref{sec:B.1} give $10^6|\mathcal C-\mathcal C_0|\le192d_5$.

For the last finite test set $F=10^6(\bar S-\mathcal C_0)-35.3M+1.2J-0.9X$. Expand in even spin products using $z_f^k=\cos(k\theta)+i\sigma_f\sin(k\theta)$. The following linear program specifies the certificate.

Use one nonnegative function on each of the rectangles $3\times3$, $2\times5$, $1\times6$, invariant under simultaneous sign reversal and zero on the constant configuration. Average their sum $V$ over translations and square symmetries. For each nonempty even subset, its coefficient in a rectangle is the mean of the function times the spin product over assignments with first spin positive. Collect subsets under translation and square symmetry.

Minimize the sum of absolute nonconstant coefficients of $F-1203.33847d_5-V$ over the real function values. The $800$ function values in \mbox{\small\texttt{verification/fifth-sign-blocks.json}} are rounded to multiples of $10^{-5}$. For these values, \mbox{\small\texttt{tools/verify\_fifth\_sign.py}} bounds the residual sum over $161$ classes by $0.00011/3$. The constant coefficient is fixed by evaluation at equal signs. Each subset lies in a rectangle with at most ten sites, so a spanning tree and a union bound give $|\langle\sigma_Q-1\rangle_{\rm sym}|\le18p\le3d_5$. Thus $F\ge1200d_5$ and $\Delta_5\ge0.001d_5>\chi_5d_5$ for positive defect.\qed

\phantomsection

\addcontentsline{toc}{section}{References}
\begin{thebibliography}{99}\small\setlength{\itemsep}{2.5pt}\setlength{\parsep}{0pt}\setlength{\parskip}{0pt}

\bibitem{ref1}
E. H. Lieb, \href{https://web.math.princeton.edu/~aizenman/OpenProblems_MathPhys/9802.OptFlux.html}{Optimal flux for the quarter-filled band}, \emph{Open Problems in Mathematical Physics} (1998).

\bibitem{ref2}
Y. Hasegawa, P. Lederer, T. M. Rice, and P. B. Wiegmann, \href{https://doi.org/10.1103/PhysRevLett.63.907}{Theory of electronic diamagnetism in two-dimensional lattices}, \emph{Phys. Rev. Lett.} \textbf{63}, 907--910 (1989).

\bibitem{ref3}
Y. Hasegawa, Y. Hatsugai, M. Kohmoto, and G. Montambaux, \href{https://doi.org/10.1103/PhysRevB.41.9174}{Stabilization of flux states on two-dimensional lattices}, \emph{Phys. Rev. B} \textbf{41}, 9174--9182 (1990).

\bibitem{ref4}
Y. Tan and D. J. Thouless, \href{https://doi.org/10.1103/PhysRevB.46.2985}{Total energy for fermions on a two-dimensional lattice in a magnetic field}, \emph{Phys. Rev. B} \textbf{46}, 2985--2994 (1992).

\bibitem{ref5}
D. C. Morse and T. C. Lubensky, \href{https://doi.org/10.1103/PhysRevB.42.7994}{Incommensurate flux phases on a square lattice}, \emph{Phys. Rev. B} \textbf{42}, 7994--8007 (1990).

\bibitem{ref6}
C. Prosko, S.-P. Lee, and J. Maciejko, \href{https://doi.org/10.1103/PhysRevB.96.205104}{Simple $\mathbb Z_2$ lattice gauge theories at finite fermion density}, \emph{Phys. Rev. B} \textbf{96}, 205104 (2017).

\bibitem{ref7}
E. H. Lieb, \href{https://doi.org/10.1103/PhysRevLett.73.2158}{Flux phase of the half-filled band}, \emph{Phys. Rev. Lett.} \textbf{73}, 2158--2161 (1994).

\bibitem{ref8}
N. Macris and B. Nachtergaele, \href{https://doi.org/10.1007/BF02199361}{On the flux phase conjecture at half-filling: An improved proof}, \emph{J. Stat. Phys.} \textbf{85}, 745--761 (1996).

\bibitem{ref9}
L. Goller and M. Porta, \href{https://doi.org/10.1007/s10955-026-03617-y}{Stability of the $\pi$-flux phase for $\mathbb Z_2$ lattice gauge theory coupled to fermionic matter}, \emph{J. Stat. Phys.} \textbf{193}, 60 (2026).

\bibitem{ref10}
E. H. Lieb and M. Loss, \href{https://doi.org/10.1215/S0012-7094-93-07114-1}{Fluxes, Laplacians, and Kasteleyn's theorem}, \emph{Duke Math. J.} \textbf{71}, 337--363 (1993).

\bibitem{ref11}
P. Ronceray and B. Le Floch, \href{https://doi.org/10.1103/PhysRevE.100.052150}{Range of geometrical frustration in lattice spin models}, \emph{Phys. Rev. E} \textbf{100}, 052150 (2019).

\bibitem{ref12}
J. Miękisz, \href{https://doi.org/10.1023/A:1023264004272}{An ultimate frustration in classical lattice-gas models}, \emph{J. Stat. Phys.} \textbf{90}, 285--300 (1998).

\bibitem{ref13}
N. Paul and G. Refael, \href{https://arxiv.org/abs/2605.06784}{Bootstrapping ground state properties of classical frustrated magnets}, \emph{arXiv} \textbf{2605.06784} (2026).

\bibitem{ref14}
J. Nie, \href{https://doi.org/10.1007/s10107-013-0680-x}{Optimality conditions and finite convergence of Lasserre's hierarchy}, \emph{Math. Program.} \textbf{146}, 97--121 (2014).

\bibitem{ref15}
M. A. Dritschel, \href{https://doi.org/10.1007/s00020-002-1198-4}{On factorization of trigonometric polynomials}, \emph{Integral Equations Operator Theory} \textbf{49}, 11--42 (2004).

\bibitem{ref16}
J. S. Geronimo and M.-J. Lai, \href{https://doi.org/10.1016/j.jat.2005.09.010}{Factorization of multivariate positive Laurent polynomials}, \emph{J. Approx. Theory} \textbf{139}, 327--345 (2006).

\bibitem{ref17}
P. G. Harper, \href{https://doi.org/10.1088/0370-1298/68/10/304}{Single band motion of conduction electrons in a uniform magnetic field}, \emph{Proc. Phys. Soc. A} \textbf{68}, 874--878 (1955).

\bibitem{ref18}
D. R. Hofstadter, \href{https://doi.org/10.1103/PhysRevB.14.2239}{Energy levels and wave functions of Bloch electrons in rational and irrational magnetic fields}, \emph{Phys. Rev. B} \textbf{14}, 2239--2249 (1976).

\bibitem{ref19}
W. G. Chambers, \href{https://doi.org/10.1103/PhysRev.140.A135}{Linear-network model for magnetic breakdown in two dimensions}, \emph{Phys. Rev.} \textbf{140}, A135--A143 (1965).

\bibitem{ref20}
Q.-R. Xu, E. Cobanera, and G. Ortiz, \href{https://doi.org/10.1103/PhysRevB.104.165140}{Bloch and Bethe Ansätze for the Harper model: A butterfly with a boundary}, \emph{Phys. Rev. B} \textbf{104}, 165140 (2021).

\bibitem{ref21}
J. Bellissard, C. J. Camacho, A. Barelli, and F. Claro, \href{https://doi.org/10.1088/0305-4470/30/21/001}{Exact random walk distributions using noncommutative geometry}, \emph{J. Phys. A} \textbf{30}, L707--L709 (1997).

\bibitem{ref22}
M.-C. Chang and M.-F. Yang, \href{https://doi.org/10.1103/PhysRevB.69.115108}{Energy spectrum of Bloch electrons under checkerboard field modulations}, \emph{Phys. Rev. B} \textbf{69}, 115108 (2004).

\bibitem{ref23}
Q. Zhang, \href{https://hexagonmath.org/2612.00394v1}{Flux rigidity and finite-size ground states of square-lattice fermions}, \emph{Hexagon} \textbf{2612.00394v1} (2026).
\end{thebibliography}
\end{document}